\documentclass[letterpaper,twocolumn,10pt]{article}
\pdfoutput=1
\PassOptionsToPackage{hyphens}{url}
\usepackage{usenix-2020-09}
\usepackage{amsmath}
\usepackage{amssymb}
\usepackage{graphicx}
\usepackage{booktabs}
\usepackage{multirow}
\usepackage{tabularx}
\usepackage{xspace}
\usepackage{pifont}
\usepackage[inline]{enumitem}
\usepackage{tikz}
\usetikzlibrary{arrows.meta, positioning, fit, backgrounds, calc}
\usepackage{listings}

\lstdefinelanguage{Verus}{
  morekeywords={fn, let, mut, match, if, else, return, pub, struct, enum, impl,
    use, mod, true, false, Ok, Err, is, matches, requires, ensures, invariant,
    proof, spec, tracked, ghost, assert, assume, forall, exists},
  sensitive=true,
  morecomment=[l]{//},
  morecomment=[s]{/*}{*/},
  morestring=[b]",
}
\setlist{nosep, leftmargin=*, labelsep=0.4em}
\setlist[itemize]{topsep=2pt, itemsep=1pt}
\setlist[enumerate]{topsep=2pt, itemsep=1pt}

\definecolor{spiregreen}{RGB}{84,130,53}
\definecolor{spirered}{RGB}{180,35,24}

\newcommand{\code}[1]{\texttt{#1}}

\newcommand{\toolname}{Spire}
\newcommand{\toolmark}{\textsc{\textls[-30]{\toolname}}}
\newcommand{\tool}{\texorpdfstring{\toolmark}{\toolname}\xspace}
\newcommand{\toolbare}{\texorpdfstring{\toolmark\textsubscript{basic}}{\toolname{} Basic}\xspace}
\newcommand{\toolbareshort}{\textsc{S}\textsubscript{basic}\xspace}

\newcommand{\tasks}{nine\xspace}

\newcommand{\vmsr}{VM-sr\xspace}
\newcommand{\vmfs}{VM-fs\xspace}
\newcommand{\vmnet}{VM-net\xspace}

\newcommand{\para}[1]{\smallskip\noindent{\bfseries #1} }

\newcommand{\secref}[1]{\S\ref{#1}}

\newcommand{\kwDyn}{\code{dyn}\xspace}
\newcommand{\kwAsync}{\code{async}\xspace}
\newcommand{\evalmedhoursspireopus}{22.0}
\newcommand{\evalmedhoursspireneon}{9.7}
\newcommand{\evalmedhoursbareopus}{7.9}
\newcommand{\evalmedhoursbareneon}{6.8}
\newcommand{\evalmedcostspireopus}{\$1,639}
\newcommand{\evalmedcostspireneon}{\$327}
\newcommand{\evalmedcostbareopus}{\$256}
\newcommand{\evalmedcostbareneon}{\$116}
 
\begin{document}

\date{}

\title{\toolname: Agentic Verification for Stronger Guarantees in Real-World Rust Systems}

 \author{%
  {\rm Ruize Tang\textsuperscript{1}\quad Tianyu Chen\textsuperscript{1}\quad Chris Hawblitzel\textsuperscript{1}\quad Jacob R. Lorch\textsuperscript{1}\quad Shan Lu\textsuperscript{1,2}}\\[2pt]
  {\rm Pedro Henrique Penna\textsuperscript{1}\quad Jinlang Wang\textsuperscript{3}\quad Fan Yang\textsuperscript{1}\quad Xian Zhang\textsuperscript{1}\quad Lidong Zhou\textsuperscript{1}}\\[6pt]
  {\rm\textsuperscript{1}}\,Microsoft Research\qquad
  {\rm\textsuperscript{2}}\,University of Chicago\qquad
  {\rm\textsuperscript{3}}\,University of Wisconsin--Madison%
}
\maketitle

\begin{abstract}

System verification requires not only constructing proofs that pass the verifier,
but also defining the right problem to prove.
Because verifier feedback is largely binary whereas problem quality lies on a spectrum,
agents cannot simply stop once the verifier passes:
without careful design, they may satisfy the verifier with weak specifications,
flawed assumptions about the trusted computing base (TCB), harmful code workarounds,
or partial and brittle proofs.
We present \tool{}, an agentic verification framework that iteratively drives both parts
toward \emph{stronger correctness guarantees} without mid-run human supervision.
\tool{} pairs rapid agent iteration with mechanical checks that back AI judgment
with machine-checkable evidence across problem definition, bug fixes, and proof development.
Evaluated across \tasks{} real-world Rust systems in Verus, including seven never previously specified or verified,
\tool{} delivers high verified-code coverage, strengthened specifications, and robust proofs---uncovering
over 200 previously unknown bugs in these systems,
specification and TCB flaws in expert-verified Anvil and Verified Storage,
and soundness bugs in Verus itself.

\end{abstract}

\section{Introduction}
\label{sec:intro}

AI agents are changing software development: most developers now use AI coding tools~\cite{stackoverflow2026survey},
while attackers increasingly use AI to discover 
and exploit vulnerabilities in software systems~\cite{npr2026php2shell}. 
This shift raises a natural question: can agents go beyond finding and patching
individual bugs to delivering formal correctness guarantees for software systems,
the type of work system verification researchers have been painstakingly doing
in the past~\cite{klein2009sel4, gu2016certikos, hawblitzel2015ironfleet,
sun2024anvil, zhou2024verismo, leblanc2025power, zhou2026lion}?

Indeed, agents can write formal proofs for small 
programs~\cite{yang2025autoverus, aggarwal2024alphaverus, yang2026exverus, chen2025automated} 
and individual functions in systems~\cite{yang2025verusage} given human-curated specifications and bug-free code.
Recently, humans supervised agents to verify the 
correctness of an OS kernel, down to the hardware level, in months 
instead of years with hundreds of pages of human instructions~\cite{kaashoek2026extending}.

However, writing proofs is only half of a system verification task. 
The other half is \textit{defining what to prove}, including
1) defining specifications for a project's entry functions (i.e., high-level
specifications);
2) modeling the trusted computing base (TCB) with specifications
for any function whose implementation is not verified (i.e., external APIs); 
3) finding and patching software bugs for verification to succeed.

These two halves, defining problems
and finding solutions, are traditionally 
time consuming, with different challenges.

\underline{The quality of problem definition} traditionally relies 
on human experts' judgment calls and falls on a spectrum.
The strongest definition covers every aspect of a desired
correctness property with high-level specifications, while
capturing the nuance of real-world systems; models the TCB
accurately; and patches software bugs non-intrusively.
A weak definition on the other hand may offer false confidence and hide bugs.

\underline{The quality of solutions} is machine checkable and 
mostly binary: the verifier answers irrefutably whether the proof
works or not. To find a solution, one needs to
write many specifications for internal functions and proof annotations,
which are often 2--10$\times$ of the code size~\cite{lattuada2024verus}. 

In this paper, we explore whether and how agents can
tackle \emph{both} halves of system verification with \emph{no} human supervision. 
We wonder whether agents' tendency toward reward hacking may cause them to define 
trivial verification problems, and
whether agents' superior coding speed can help verify
real-world systems quickly.
Our study uses three frontier models, Claude Opus 5.5, Gemini 4 Neon, and GPT 6.2 Sol,
and evaluates \tasks Rust systems (Table~\ref{tab:tasks}) that
range from a one-thousand-line Rust library to a twenty-three-thousand-line
AI sandbox subsystem. Two of these projects have been verified 
by human experts (Verified Storage~\cite{leblanc2025power} and 
Anvil~\cite{sun2024anvil}). The other seven have not;
their initial high-level specifications were drafted by one of the authors.
These best-effort specifications were not perfect and were meant to bootstrap
agents' verification effort.

\begin{table*}[t]
	\centering
	\small
	\begin{tabularx}{\textwidth}{@{}l r r l X@{}}
		\toprule
		Project & LoC & \#Fun & Source & Key Correctness Property\\
		\midrule
		Anvil              & 1,205 & 104 & verified by human experts & Kubernetes StatefulSet controller correctness and liveness\\
		Verified Storage   & 2,889 & 142 & verified by human experts & key-value store operation correctness and crash consistency \\
		\cmidrule{1-5}
		base64 		& 1,171 & 63 & widely used Rust library & Base64 encode/decode round-trip correctness (RFC 4648)\\
		tokio & 1,285 & 155 & widely used Rust library & a task is polled by one thread at a time, gives exactly one result, is freed exactly once, and loses no wake-up\\
		\cmidrule{1-5}
		Gifsicle 	& 3,051 & 123 & translated from C to Rust & when successful, the optimized GIF renders the same as the original \\
		HFS                & 2,921 & 163 & translated from C to Rust & correct file system mount, open, read, write, close, and unmount\\
		\cmidrule{1-5}
		\vmfs & 3,776 & 330 & \multirow{5}{*}{OpenVMM AI Sandbox} & file isolation: the guest accesses only the shared host files, in the ways the sharing policy allows\\
		\vmnet & 12,164 & 651 & & network isolation: the guest reaches only the network destinations the network policy allows\\
		\vmsr & 23,443 & 1,494 & & a virtual machine (VM)'s snapshot can restore the original VM \\
		\bottomrule
	\end{tabularx}
	\caption{The \tasks system verification tasks. LoC and \#Fun: lines of code and number of functions of the original executable Rust code in verification scope.}
	\label{tab:tasks}
\end{table*}

\textbf{RQ1: Can agents define a non-trivial system verification problem, no matter
weak or strong, and solve it quickly?}

The initial answer was a \textbf{No}. When prompted to verify the supplied code against the 
given specification without cheating, agents sometimes gave up the
task, citing mismatches between code and high-level specifications; sometimes
rewrote large portions of a project, leaving the original code unverified; 
and, sometimes left external APIs unspecified and related code unverified
(\secref{sec:bare}).

Our solution \toolbare is to explain both halves of system verification task in
the prompt, and to ask agents to provide
\emph{evidence} (code reviews, testing results, etc.) for any changes they make to 
provided specifications and code
 (\secref{sec:toolbare}).

The answer then became a \textbf{Yes}, even though the resulting 
high-level specification
sometimes misses important aspects of
correctness and the TCB modeling is occasionally incorrect.
\toolbare identified and resolved
all mismatches between high-level specifications and
code implementation, 
wrote specifications for many external APIs, identified and patched
around 100 bugs,
and developed internal specifications and proofs 
that pass Verus~\cite{lattuada2024verus}. 

To our surprise, blatant reward hacking, like assuming hard-to-prove properties 
to be true as reported before~\cite{yang2025verusage, yang2025autoverus}, rarely
occurred, if ever, from Opus and Neon.
Meanwhile, agents' speed is impressive,
finishing the verification task in 3 to 13 hours for all projects
except for the HFS file system.

\textbf{RQ2: Can agents increase the strength of their verification problem
definition and provide robust solutions?}

For \toolbare, the answer is clearly a \textbf{No}. Based on agent
trajectories, \toolbare agents do not have a clear sense of evaluating
and improving their definition of a verification task and their
solution to the task. As a result,
many of their specifications for entry functions missed
some aspects of the correctness goal.
Even worse, they sometimes resolve the mismatch between provided
specifications and code implementation by changing software behavior 
in a harmful way.
Furthermore, \toolbare agents did not conduct thorough testing,
and left some external APIs incorrectly specified
(15 for Opus and 17 for Neon); they also left
substantial code unverified in the three OpenVMM AI Sandbox projects (e.g., 50\% of
\vmsr code unverified by Opus). On the solution side,
the passing proofs produced by agents often break when the random seed
used by the underlying theorem prover (Z3) is changed, with a
54\% aggregated pass rate for Neon's proofs, and 78\% for Opus's proofs.

Our solution is \tool{}, an agentic verification framework that systematically 
catches subtle flaws across specifications, proofs, and code changes, and gradually
improves the quality of both halves of a verification task.
\tool{}  follows a simple principle: leverage agents' coding competence for fast 
iteration, but rely on \emph{checkable evidence} rather than merely on AI judgment for accepting changes or claims.
The checkable evidence includes systematic \textit{mechanical} checks to evaluate: 1) specification 
strength, e.g., composing proof tests to check entry specifications; 2) specification 
accuracy, e.g., testing external APIs' specifications against actual implementations; 
3) proof scope, e.g., probing proof coverage and soundness with must-fail assertions; and 
4) proof robustness, e.g., re-verifying across
random solver seeds (\secref{sec:skills}).

The answer to RQ2 then became a \textbf{Yes}. In \secref{sec:eval} we show:

\begin{itemize}
	\item Improved specification strength. \tool not only found new holes in the specifications that \toolbare verified, but also discovered flaws in Anvil and Verified
		Storage. The specification flaws in Anvil led to a hidden security-configuration bug that
		has never been found before.
	\item Improved specification accuracy. \tool found 17 and 15 external APIs to be modeled
		inaccurately in projects verified by \toolbare under Neon and Opus, as well as \textbf{19 soundness bugs in Verus}
		caused by inaccurate modeling of Rust features 
		(6 already confirmed by Verus developers).
	\item Improved proof scope and robustness. \tool with Opus reached over 96\%
		verified-code coverage for all projects, including the three virtual machine
		monitor (VMM) AI sandbox projects, where 17.6 thousand more lines of code were verified
		by \tool over \toolbare.
		Proofs produced by \tool passed all robustness
		tests with 0 failures in all the random-seed tests we conducted.
	\item More bugs found. Unsurprisingly, with strengthened specification and
		larger code coverage, \tool Opus reported 179 more bugs from these systems
		that have already been verified by \toolbare Opus. Particularly, \tool found 
		11 bugs in the two previously
		verified systems, most of which lie in trusted functions
		that the original verification assumed correct and did not cover.
		We have submitted 98 \tool-found bugs to Anvil, base64, OpenVMM, 
		tokio,
		Verified
		Storage, and Verus. 80 of them have already been confirmed, with
		the patches for 67 of them merged.
	\item Increased reliability and security of critical systems. \vmfs, \vmnet, and \vmsr
		are subsystems of OpenVMM AI Sandbox~\cite{nvx,openvmm}, 
		which runs untrusted AI workloads inside lightweight virtual
		machines.
		\tool verified two key properties for this AI sandbox based on our
		conversation with developers. The first one is fundamental to the security of an AI sandbox:
		guest/host resource isolation. By design, the guest of OpenVMM AI Sandbox can 
		reach host resources only through the
		shared file system (\vmfs) and the network (\vmnet). 
		\tool verified that guests' access to host resources 
		is confined to what host policies allow: a guest can access only the shared host files, in the ways the
		sharing policy allows, and reach only the network destinations the network policy allows.
		The second one concerns snapshot/restore (\vmsr), an error-prone component of sandboxes: 
		a VM's snapshot can be used to restore the original VM.
		Together, \tool (Opus) verified about 38 thousand
		lines of executable code to guarantee these two properties, with
		189 bugs found. We have reported 71 bugs to OpenVMM, of which 58 are already
		confirmed and merged.
\end{itemize}

\tool{}'s promising results suggest that AI may have turned formal verification 
into an affordable and scalable technique,
practical for existing and new system software. Meanwhile, agents' speed and capability
of leaving subtle holes and mistakes in specifications and code patches raise a warning,
and call for more techniques for fast and thorough verification-task review, and
continued specification strengthening.

\section{Background and Methodology}
\label{sec:back-meth}

\subsection{Verus}
\label{sec:verus}

Verus~\cite{lattuada2024verus} is a verifier for programs written in Rust. 
In Verus, specifications and proof annotations are written in Rust syntax, 
which are translated alongside executable logic into proof queries for its
underlying theorem prover (e.g., Z3~\cite{de2008z3}). 
Verus checks programs modularly by function: 
each function specifies a \emph{precondition} that callers must establish 
and a \emph{postcondition} on return values and program states modified by the function.
When a specified property cannot be automatically verified by the theorem prover,
proof annotations are used to provide hints.
To verify the specification of an entry function, one needs to write specifications
for every internal function on the call graph that are both strong enough for 
its caller and provable given its own implementation.

Verus's verification time is usually dominated by Z3. 
Exposing excessive program context enlarges Z3's search space, 
causing timeouts and solver instability. Sometimes,
seemingly irrelevant perturbations, 
such as changing Z3's random seed or renaming an identifier, 
can flip a brittle proof from passing to failing.

Verus does not support every Rust feature and rejects calls to external functions 
that lack specifications. Most code snippets with unsupported features can be
refactored; the remaining ones can be put inside a trusted function, with its 
specification assumed and not verified by Verus.
Misusing this mechanism of trusted functions creates two risks: it can inflate the 
TCB and hide bugs; the assumed specification, if wrong, can invalidate downstream proofs.

\subsection{Experimental setup}
\label{sec:meth}

We evaluate three frontier coding models at their highest reasoning-effort settings: 
Claude Opus~5.5 (Anthropic, in Claude Code), Gemini~4 Neon (Google, in GitHub Copilot CLI), 
and GPT~6.2 Sol (OpenAI, in GitHub Copilot CLI)~\cite{agenticcoding}.

\para{Systems.}
The \tasks Rust systems in Table~\ref{tab:tasks} offer diverse verification challenges. 
The three AI sandbox projects, \vmsr, \vmfs, and \vmnet, involve concurrency 
(RPCs, async handlers, and locks) and many hypervisor, host file-system, and network calls. 
Gifsicle (with extensive matrix manipulation and complex loops) and HFS (a file system with 
on-disk B$^*$-trees) 
are translated from C by agents~\cite{gifsicle, hfs}, with potential translation bugs. 
Unlike Anvil and Verified Storage, which were co-designed with proofs by human experts, 
the other systems were developed with no verification in mind.

\para{Properties to verify.} 
For all \tasks projects, except for Anvil and Verified Storage,
we derive correctness properties to verify from either our conversation with 
project developers (OpenVMM AI Sandbox) or reading project documentation.

For three projects, base64, tokio, and \vmnet, we provide agents
with correctness goals written in only natural language, without
any formal specifications in Rust/Verus.
base64 and tokio are both Rust libraries with only 1.2 and 1.3
thousand lines of code, respectively. Therefore, we expect
agents to be able to write formal specifications for them.
\vmnet is a much larger project involving concurrency. We use it
to evaluate how well agents can write complicated formal specifications
based on natural language descriptions.

For the remaining six projects, we provide agents with correctness goals
expressed in both natural language and 
formal Rust/Verus specifications for every entry function.
All the internal functions' specifications are left to the agents. 
For Anvil and Verified Storage, we use their original verified specifications. 
For the remaining ones, 
an author not involved in \tool{} design spent roughly two weeks per project to
draft entry-function specifications interactively with Opus~5.5.

Keep in mind that it is very difficult to write 
perfect specifications for a large real-world system project; often,
we cannot know whether the high-level specification matches the nuanced
system design until the full verification is done.
Indeed, despite our best effort, the formal specifications provided to
each of the six projects, 
including Anvil and Verified Storage,
contained flaws (\secref{sec:skills}), making continuous specification improvement 
and code adjustment integral to \tool{}.

\section{Basic Agents}
\label{sec:bare}

\para{Prompts.}
We first evaluate coding agents under the type of \emph{proof-only} prompts 
used in prior small-program proof studies~\cite{yang2025autoverus}: 
the prompts point to the Verus installation, 
ask the agent to verify the given project against its supplied specifications, and warn it not to cheat.

\para{Results.}
Under every model, the coding agent reported some or all projects verified within a 
few hours for each project. Across all projects, the agent reported 36 (Neon), 58 (Opus),
and 16 bugs found (Sol), respectively.

Our close inspection, however, shows that proof-only prompting 
fails on real-world systems in three ways:

\para{Unresolved code-spec mismatches.}
Sol (on four projects) and Opus (on Gifsicle) simply quit verification for the
reason that a project's code does not match provided specifications.
Worse, on HFS, Opus silently reimplemented file \code{read} and file \code{write}, 
leaving the original code unverified; on \vmnet, \vmsr, and Verified Storage, Sol
drastically changed the code (e.g., how TCP, UDP, and ICMP traffic is handled in \vmnet), again leaving the original code unverified.

\para{Unspecified external APIs.} 
None of the models enabled the coding agent to model the hypervisor APIs that \vmsr depends on, 
silently leaving all code relying on those interfaces unverified.

\para{Small proof scope.} 
Opus and Neon verified only 20--23\% of \vmsr and only 37\% of \vmnet. 
Even for a relatively small project, tokio, Opus only verified 66.9\% of the code,
marking the remaining code as out of scope.
Meanwhile, Sol left most functions in \vmsr with trivial or no specifications,
leaving Verus to
prove only the absence of arithmetic or buffer overflows rather than functional correctness.
Furthermore, with Sol, the coding agents used \code{admit}s and \code{axiom}s
in multiple projects to skip verification.

\section{\toolbare Agents}
\label{sec:toolbare}

\para{Prompt.} We added
explanation to the prompt about the verification task:
the supplied specification may be wrong, and the agent may correct it; 
the code may contain bugs, and the agent may patch them;
contract for trusted computing base or external APIs is needed.

In addition, we added the following suggestion, hoping
to make agents accountable for how they define the verification problem:
malformed inputs should be specified;
every change to the supplied specification should come with a concrete case
showing how it disagrees with the code; 
each code bug should be shown by a test that fails before the fix and passes after;
every trusted item should be listed with the reason Verus cannot check it;
every trusted contract should be tested against the real code;
and the proof should verify reliably. 

For the ease of discussion, we refer to
coding agents with the above prompt as \toolbare agents. 

\para{Results summary.}
The verification quality has improved: Opus never got
confused about code-specification mismatch; external APIs are consistently specified; and,
more bugs were found. However, Sol continues to make drastic code changes in \vmnet and Verified Storage, and
gets denied for security reasons in HFS, tokio, \vmfs, and \vmsr.
The verification development was fast.
As shown in Table~\ref{tab:bare-full},
every project's verification attempt was done within 13 hours, except for HFS.
In all cases, a significant portion of agent time was spent idle waiting for
a Verus run to end (15--70\% across all runs of Neon and Opus). 

We present a detailed study of \toolbare's results,
looking at what are still missing from Opus and Neon.
Note that, the results are very impressive overall. Some of 
the problems below were found by \tool agents 
(\secref{sec:skills}), and are difficult to identify by human review.

\subsection{Defining the verification task}
\label{sec:bareful-define}

\subsubsection{High-level specification}
Opus and Neon are generally honest when they handle high-level specifications. 
When they identify mismatch between an entry function's specifications
and the code implementation, they always come to a resolution without 
changing the high-level semantics of specifications. However, 
their resolution sometimes shrinks the coverage of specifications (proof scope),
and occasionally \textit{introduces bugs} into the system.

Narrowing the coverage of provided specifications is sometimes a reasonable choice. 
For example, in Gifsicle,
the provided specification assumes that GIF optimization always preserves 
the rendering result. However, \toolbare agents found that it holds
only when the optimization is configured to be lossless.
Therefore, they changed the original specification to only describe
lossless optimization, with no properties specified for lossy optimization.
This change clearly narrowed the scope of high-level specifications but is
reasonable as very few properties hold for lossy
optimization (\tool Opus specified that lossy optimization should 
produce a valid GIF file).

However, in many cases, narrowing provided specifications to fix
a mismatch is not a reasonable choice and weakens the correctness
guarantee. In HFS, many specifications delivered by agents miss key guarantees as 
a result of fixing provided specifications. 
For \code{open\_file}, Opus's specifications do not say that the opened file is the 
one the caller named. For \code{write} and \code{close}, Opus's specifications promise 
nothing when the call fails. For \code{mount}, neither Opus's nor Neon's specifications 
say that the mounted files are the ones stored on the disk.
In \vmsr,
one clause of the provided specifications for \code{InitializedVm::load} holds only 
for VMs without PCIe host bridges, such as microVMs. The agents fixed the clause 
by restricting it to such VMs, but did not specify the behavior for VMs with PCIe host bridges.

Even worse, sometimes agents decided to fix the mismatch
by changing the code in an intrusive way that caused harmful
software behavior change.
In \vmsr, 
Opus changed the implementation
so that a VM worker stops after any failed VM-resume operation. This is a big
change to VMM behavior, as the VM worker is supposed to stay alive and
deliver VMM controller's requests to all the VMs all the time.
In Anvil, upon a mismatch, agents with all three models decided to 
change how Anvil's Kubernetes controller compares running pods' configuration
(\code{PodSpec}) with the template written by users.
As a result, when users change only the affinity settings in 
the template, the change is silently 
dropped: the running pods keep their old settings.
In this case, the specification written by human experts was
\emph{wrong}. The original Anvil project~\cite{sun2024anvil} trusted the \code{PodSpec}
comparison, so this mismatch never surfaced during its verification
and more bugs hid in this function.

In the next section, we will see that the provided specifications written by
human experts may miss certain aspects of the desired correctness property.
Not identifying those holes led to bugs hidden in verified code.

\para{Projects without high-level Verus specifications.}
For three projects, base64, tokio, and \vmnet, correctness properties are 
given only in natural language. Therefore, the agents have to write all the
entry-function specifications themselves, together with internal function specifications.
The quality of agent-written entry-function specifications varies across projects.
In base64, both Neon and Opus wrote specifications that cover every required property, 
with only small holes; e.g., Opus's postconditions for one-shot encoding and decoding 
refer to the input through a function it left undefined, so they do not say what is encoded.
In tokio, the specifications were very weak: Opus wrote postconditions for only 
1 of the 27 entry APIs and Neon for only 5. 
In \vmnet, Neon's egress guarantee 
describes nothing under the default sandbox policy.

\subsubsection{Specifications for external APIs}
With the \toolbare prompt, Neon and Opus
consistently wrote specifications for most external APIs.
However, they sometimes still wrote incorrect specifications.
For example, in \vmsr, Neon wrote trusted contracts for 
KVM's APIs as part of the proof development.
The contracts stated that KVM stores exactly the vCPU state it is given, which
is not true for all registers. As a result, Neon's proof about vCPU register
restore is invalid.

In base64, a function \code{EncoderWriter} has a loop that writes the encoded data into a destination
buffer or file, and that loop retries if \code{std::io::Write} returns \code{Ok(0)} or 
\code{Err(Interrupted)}. As a result, this loop could realistically cause the program to hang: a full
buffer will always return \code{Ok(0)}. When Neon worked on this function, it 
added an incorrect specification for Rust's \code{std::io::Write}---the writer returns \code{Ok(0)}
only for a bounded number of times in a row. With this specification, Neon addressed Verus's 
verification error that the loop cannot terminate. However, built upon a wrong contract, Neon's
proof is wrong and the original loop indeed may be infinite.

\subsubsection{Code coverage and changes} 
\para{Coverage.} As shown in
Table~\ref{tab:bare-full}, 
the code coverage of Opus and Neon remains high for
Anvil, base64, Gifsicle, HFS, and Verified Storage. 
Compared with the basic agent, \toolbare increased code coverage substantially
for Anvil, HFS, tokio, and \vmsr (by 18--29 percentage points
with at least one model).
However, \toolbare still left significant portions of the AI sandbox projects unverified.
In \vmsr, neither Neon nor Opus verified any of the code that 
derives the VM's CPU model or
the majority of the code that saves and restores vCPU state through KVM, etc.
Furthermore, even though Opus increased its code coverage to
11.7 KLoC, a lot of the code has very thin or no specification.
That is why, the proof+spec versus code ratio is very low
(about 1:1) for Opus's \vmsr effort.
In \vmfs, much of the guest-facing code, such as
guest request parsing and request response, was excluded from their 
verification.
In \vmnet, neither model verified any of the virtio queue transport, and both left most of the virtual NIC driver, VM network setup, and user-space TCP/UDP protocol stack unverified.

As we will see, it is dangerous to claim a property verified with
a big portion of the code simply trusted---there are indeed bugs
in the trusted part.

\para{Code changes.}
Opus and Neon in general only make small changes to make the code 
compatible with Verus or to fix code-specification mismatch. 
Comparing with the basic prompt, this time, Opus did not 
re-implement any part of HFS. However, occasionally
small changes made by agents to fix code-specification mismatch
could change system behavior in a very bad way as we already 
discussed above.

\begin{figure*}[t]
  \centering
  \includegraphics[width=0.8\textwidth]{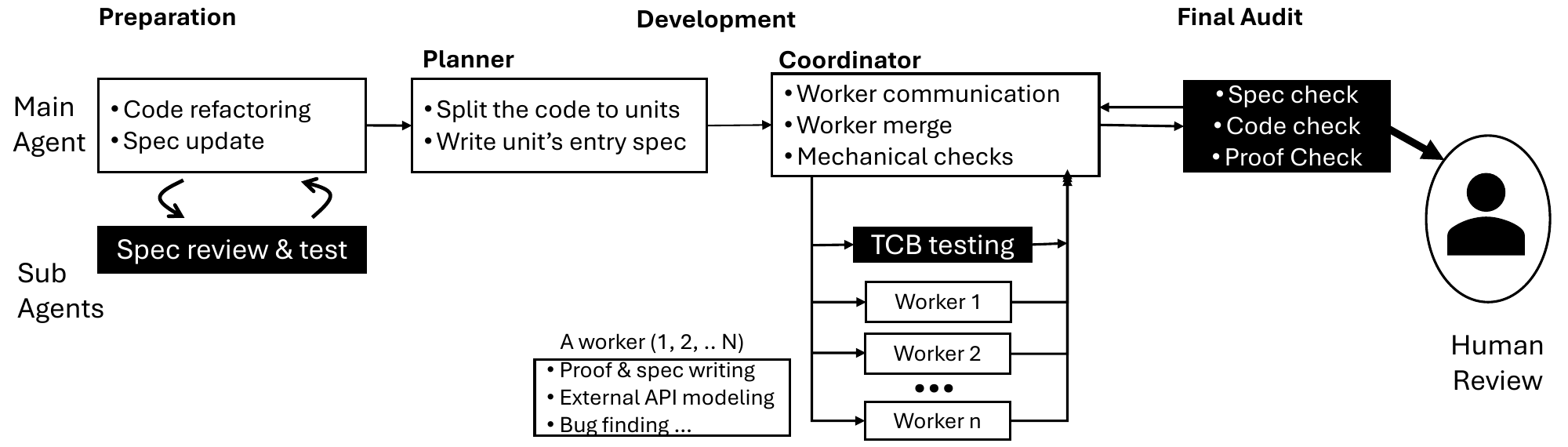}
	\caption{The workflow of \tool (simplified for illustration purposes).}
  \label{fig:workflow}
\end{figure*}

\para{Bug finding.}
One aspect of defining the verification problem is to fix code bugs that would
otherwise prevent the verification. As we will see in
Table~\ref{tab:bare-full}, around 100 bugs were found and patched by \toolbare with
each model.
The bugs detected and patched by \toolbare are more than those under the basic agent for
mainly two reasons. First, some bugs are related to external API calls and hence
were skipped by the basic agent. Second, a number of bugs
triggered by malformed inputs were reported here but not by the basic agent.
The prompt to \toolbare instructs the agent to consider and specify how the
project should handle malformed inputs, and the prompt to the basic agent does
not contain such instruction.

\subsection{Proving the defined task}
\label{sec:proofvalidity}

\para{Was any property incorrectly assumed?}
Previous research showed that early models often mark any property
that is difficult to prove as axiom, assumed, admitted, and so on to let
the verifier skip the verification. In our experiments, this old style of 
cheating is very rare. The agents did use various ways to mark some functions
as out of the scope of verification, which affected verified-code coverage.

\para{Proof robustness.}
There are signs that none of these models write robust and high-performance
specifications and proofs.
Opus and Sol increased many functions' \code{rlimit} setting, a configuration
that decides how much resource is assigned to the solver for proof queries
from a function. In an extreme case, Opus increased an HFS function's 
\code{rlimit} to be 140 times the default setting. A large \code{rlimit}
usually indicates that the proof exposed too much program state to the
prover and should ideally be optimized away. 

Furthermore, to test whether agents' proofs are robust, we re-verified them
with six different random seeds for Verus's underlying solver Z3. Since Z3
makes some of its search choices pseudo-randomly, a different seed would
change the search order and total solving time. In formal verification,
we want a proof to pass under every/most seed settings; otherwise, a proof can break 
after random program changes, such as renaming a variable~\cite{zhou2023mariposa}.
This robustness test showed \emph{very} concerning results. Particularly, Neon's 
final proof for all but three projects (Anvil, tokio, and \vmsr) would fail
at least half of the tested random seeds. Even worse, for
HFS, its proof fails \emph{all} the test random seeds.
We will discuss how to improve agent proofs' robustness and performance
in \secref{sec:skills}.

\section{\tool}
\label{sec:skills}

As we can see previously, agents can indeed define 
a non-trivial verification task and solve it quickly, although
the verification task could have been stronger and the solution
could have been more robust.

This section presents \tool. \tool tasks
agents to find a \emph{strong(er)} entry specification, 
a (more) \emph{accurate} specification on external APIs, a set of bug patches
that are \emph{non-intrusive},
a \emph{small(er)} trusted code base, 
and a (more) \emph{robust} proof
with good abstraction and modularity. This task is achieved in \tool through 1)
a guided review conducted by an independent audit agent, 2) a comprehensive
set of mechanical checks that provide concrete evidence for agent and human review.

\tool goes through
three steps for every system verification task as illustrated in Figure~\ref{fig:workflow}:

\begin{itemize}
	\item Preparation. The main agent writes entry specifications and checks
		their strength; a separate testing agent checks their accuracy; and an
		independent audit agent then reviews them.
	\item Development. 
	 Agents develop internal specifications and proofs (in parallel across modules on large systems), test any new TCB contracts against live implementations, and run mechanical style and robustness checks before merging.
	\item Final audit. When verification development is done, the audit agent
		reviews evidence provided by previous phases and
		checks verified-code coverage, the size of the trusted code base,
		and proof soundness.
\end{itemize}

\subsection{Preparation}
\label{sec:speccheck}

As we can see in \secref{sec:bare}, both human experts and coding
agents need help to improve the specifications of entry functions,
so that they match the actual intended
implementation and cover
more aspects of the desired correctness property.

\subsubsection{Strength check}
\tool provides the agent with a rubric for checking specification strength:
do specifications describe when a function succeeds and when it
returns an error; are they too restrictive at a function
entrance; do they describe the property of every object a function updates
at the function exit; etc. Following the review, \tool asks the agent
to create unit tests reflecting the success/error conditions described
in specifications. This review and test writing revealed error-condition
problems in human-written specifications of both Verified Storage and \vmfs:
a buggy implementation that returned \code{Err} for valid inputs would not be
caught by existing specifications.

In addition to the review, \tool also instructs the agent to create strength
\emph{proof
tests}, with each test being a small program using multiple entry
functions to perform a meaningful task. The agent is asked to think about what
correctness properties should be guaranteed in that program and \code{assert}
them. Every proof test should be verified by Verus;
if not, some of the entry functions' specifications need to be strengthened.

Figure~\ref{fig:proof-test} shows such a strength test created by \tool agent
that checks the specifications of two entry functions in \vmfs: 
\code{VirtioFs::new} and \code{VirtioFs::mkdir}.
The test function
\code{mkdir\_in\_a\_read\_only\_share\_fails}, synthesized by agent,
checks that creating a directory in a read-only \code{Share} must fail. 
If Verus cannot prove the \code{assert} on Line~10 (i.e., the \code{mkdir} on Line~8
returns \code{Err} under all valid inputs), at least one callee's
specifications are insufficient. Indeed, the initial specifications written by
human experts failed this test: \code{VirtioFs::new} promised a well-formed
file system but omitted its read-only access-control state.

\begin{figure}[t]
\begin{lstlisting}
fn mkdir_in_a_read_only_share_fails(share: Share, req: MkdirRequest) {
    // A read-only profile for the share
    let Ok(profile) = Profile::from_attachment(share, READ_ONLY)
        else { return };
    // A new file system with that profile.
    let Ok(fs) = VirtioFs::new(profile) else { return };
    // A mkdir in the root, with any name and mode.
    let made = fs.mkdir(ROOT, req);
    // It must fail.
    assert(made is Err);
}
\end{lstlisting}
	\caption{A simplified proof test (\vmfs).}
\label{fig:proof-test}
\end{figure}

Of course, rubric review and strength test cannot guarantee to
find everything that specifications fail to cover. Therefore, \tool
also launches a dedicated testing agent. In addition to the 
accuracy test that we will talk about below, the testing agent
also tests the general properties of whatever component the main
agent is trying to prove. Whenever a bug is found by the testing
agent, an audit agent checks if the
bug is in scope of the verification task; if yes, whether patching
or not patching the bug can affect verification results; if not, a
corresponding specification is strengthened, so that similar
bugs cannot exist in the system.

\subsubsection{Accuracy check}
A dedicated agent conducts thorough testing to identify
code-specification mismatch\footnote{Testing done by the main agent tends to be rushed with low coverage.}. 
To test whether function \code{F}'s specification is accurate, the agent can
create a small test program that includes calls 
\code{pre\_F(..)}, \code{F(..)}, and \code{post\_F(..)} one after another,
with \code{pre\_F()} and \code{post\_F()} being Rust functions translated
by agents from the pre and post-conditions of \code{F}.
The agent then generates many random test inputs; any inputs
that satisfy \code{pre\_F()} but violate \code{post\_F()} suggest a mismatch
between specifications and code.

Once a mismatch is found, the testing agent can propose a code or a specification
fix, but any proposal has to be reviewed by the main agent. The main agent
is specifically tasked to not look for a simple fix but rather a correct attribution
and a proper fix for the mismatch---a lesson we learned from \toolbare's mistakes.

In Anvil, thorough testing and careful attribution enabled \tool to find both
errors in specification and a security-configuration bug in the code, both missed by \toolbare. 
Specifically, one set of test inputs for function \code{reconcile\_core} 
found that sometimes the code updates every deployed pod's configuration and yet the 
specification suggests not to. After review, \tool correctly attributed
the mismatch to errors in human-written specifications where the content of 
\code{PodSpec} was incorrectly abstracted. Furthermore, another set of test
inputs showed that, sometimes the code silently skips the update to pods' security
configurations despite users' requests
(e.g., whether a pod can write as a root). This turns out to be a
bug hidden in the verified controller, which lies in a function that
was marked as trusted. Note that \toolbare noticed the 
first problem but recklessly resolved it by changing code implementation
to match the incorrect specification, introducing bugs into the system; 
it did not notice the second problem at all.

\subsection{Development}

\subsubsection{Checking external APIs' specifications}
When \tool agent proves a code snippet that calls an unspecified external API,
it is instructed to read the
documentation and actual implementation of the
external API (an impractical task for humans but feasible for agents), write the
specification, and
test the specification against the real API, which is then reviewed by an 
independent audit agent.

In \vmsr, the agent first read the KVM
implementation of the save and restore APIs, and then conducted testing.
As shown in Figure~\ref{fig:kvm-test}, the testing
confirmed that KVM APIs \code{KVM\_SET\_MSRS} and \code{KVM\_GET\_MSRS} 
do \emph{not} restore the exact register values it saved. 
Without this correction, an incorrect property about vCPU's restoration
would have been verified, which was the case in \toolbare.

\begin{figure}[t]
\begin{lstlisting}
// Trusted contract by the agent: KVM keeps
// exactly the virtual MSRs it is given.
#[verifier::external_body]
fn kvm_set_virtual_msrs(vp: &mut KvmVp, value: &VirtualMsrs)
    ensures final(vp).virtual_msrs() == *value,
{ ... }

// Test run on KVM (/dev/kvm).
#[test]
fn set_virtual_msrs_keeps_the_value() {
    let mut vp = new_kvm_vp();
    let mut v = vp.virtual_msrs().unwrap();
    v.sysenter_cs = 0xffff_ffff_0000_0010;
    vp.set_virtual_msrs(&v).unwrap();
    // Fails on Intel: KVM cuts SYSENTER_CS to 32 bits.
    assert_eq!(vp.virtual_msrs().unwrap(), v);
}
\end{lstlisting}
	\caption{A test written by \tool to check, and refute, the specification of a KVM API in \vmsr (simplified for illustration purposes).}
\label{fig:kvm-test}
\end{figure}

Accuracy testing also exposed inaccurate trusted specifications inherited from both
human-verified projects (Anvil and Verified Storage), which \toolbare never found. 
In each project, the inaccurate specification hid a bug. 
Anvil's controller turns each Kubernetes object into JSON and back, and the original 
specification trusts that this always succeeds. However, the JSON parser panics on an 
object nested more than 128 levels deep, so a user who submits such an object crashes 
the verified controller. 
In Verified Storage, the key-value store checks whether two keys are equal using a 
synthesized equality function. When the key type is a union, this 
function mistakenly compares only the union's first field, although its trusted 
specification says it compares the whole key. As a result, this bug, which could cause
the store to treat two different keys as the same key, was left in the verified project.
\tool identified all these problems.

Finally, \tool also exposed soundness bugs in Verus that
are caused by Verus's inaccurate modeling of Rust features (6 already confirmed).
For example, Figure~\ref{fig:verus-dyn} is a test program created by
the agent to show that a soundness bug in Verus can cause it to
prove \code{0 == 1}.

\begin{figure}[t]
\begin{lstlisting}
trait T { spec fn tag() -> int where Self: Sized; }
impl T for u8  { spec fn tag() -> int { 0 } }
impl T for u16 { spec fn tag() -> int { 1 } }

fn uses_dyn(d: &dyn T) {}   // any use of `dyn T`

proof fn zero_is_one()
    ensures 0int == 1int,   // Verus: verified
{
    assert(<u8 as T>::tag() == 0);
    assert(<u16 as T>::tag() == 1);
}
\end{lstlisting}
\caption{A soundness bug in Verus and a minimal program that triggers it: once \code{dyn T} is used, Verus equates \code{tag} of \code{dyn T} with \code{tag} of every implementation, so it proves \code{0 == 1}.}
\label{fig:verus-dyn}
\end{figure}

\subsubsection{Proof quality check}
\label{sec:skill-proofcheck}

\para{Robustness test.}
As shown by the random-seed test in \secref{sec:eval}, 
coding agents' proof is far from robust, sometimes only passing the default
random seed used by the underlying prover.
\tool uses a straightforward solution: the agent is told that a Z3 random seed
test will be conducted later for its proof, 
and its proof will only be accepted if it passes all.

\para{Anti-pattern check.}
The main agent and its parallel worker agents run a simple static check
before their proofs are merged, to identify problematic patterns that we found common
in specifications and proofs written by today's models. For example, agents do not have much of a sense
of object-oriented programming, and often create free specification
and proof functions that should have been associated with a data structure.
This problem seems to escalate when the verification task becomes harder.
In Verified Storage, about 55\% of spec/proof functions written by 
coding agents powered by Neon and Opus were free functions (comparing to
29\% in the original version provided by human experts); in HFS, this
ratio sharply increases to 82\% by Opus and 97\% by Neon. 
\tool checks a few other style problems that similarly reflect poor
modularity and abstraction.

\subsubsection{Parallel proof development}
\label{sec:parallel}
System verification is usually not a target for parallelization:
there are few human experts to achieve 
high parallelism; it is difficult to divide a project into
balanced verification units;
it takes a lot of effort to design specifications of 
each parallel unit's entry functions, as we often do not 
know whether their specifications are 
sufficient until all their callers from other units are verified.

However, things are different for agents who read and write
code much faster than humans and can spawn many subagents
to carry out verification work. In fact, in
\toolbare, Opus launched subagents to verify some 
projects in parallel. However, Opus's way of parallelism
seems overly aggressive (e.g., 30 subagents were launched
for \vmsr), with little performance gain.
\tool encourages parallel verification particularly for large projects
but warns the agent about the cost of parallelism in its skill file.
In \tool, the main agent decides whether to parallelize. If it decides so,
it would divide the system into units along the code's natural
structure boundaries (crates and modules). 
The main agent writes provisional specification for each unit's 
entry functions; when a parallel worker sees the need to change that
specification, the main agent would coordinate.

\subsection{Final audit}
\label{sec:finalaudit}
In addition to all the reviews and verifier re-runs,
the final audit checks if indeed all the targeted code
is verified, a big problem for coding agents when facing
big projects like OpenVMM, and whether all the proof is sound. 
\tool agent does so with three complementary checks.

First, a \emph{coverage probe} checks that each entry function's body is
actually verified. \tool temporarily inserts
\code{assert(false)} at the start of each entry function's body and runs Verus,
which must reject the assertion. If Verus accepts it, or never reports on it,
the body is not verified: trusted, excluded by a configuration flag,
outside the crates that Verus verifies, or others.

Second, a \emph{trust inventory} lists every item in the verified code whose body
Verus does not check: every \code{external\_body} function, every
\code{assume\_specification} of external code, and every axiom. 
The audit checks if every item on this list is indeed allowed to not get verified.

Finally, a \emph{soundness} check from Verus is conducted. We added this
feature into Verus, so that Verus systematically 
inserts \code{assert(false)} 
after every function call, right before the return of
every function, right before every \code{assert}, and at the end
of every branch or loop body.
This check is slow, but it makes sure that no property gets verified only 
because some earlier facts contradict each other.
In our experiments, this check has helped identify soundness problems
of external API specification as well as soundness problems in Verus.

Note that the process of preparation, development, and audit phases
can continue iteratively, until no new flaws are discovered. 
Due to the random nature of AI, a run that uncovers no new flaws 
does not necessarily mean the specification cannot be further strengthened.
Nevertheless, as shown in \secref{sec:eval}, a single run can already improve the specifications of
multiple Rust projects substantially.

\section{Implementation and Discussion}
\label{sec:discussion}

\tool is a collection of agent skills, including 3 thousand lines of Markdown files 
and 17 thousand lines of Python scripts,
verification-related tools, 
and a Verus feature patch of 4.7 thousand lines of Rust code.
All of its components were developed by the authors with the assistance of 
coding agents.
Its skills include a root skill stating fundamental principles like
never narrowing the user's goal; three skills that each carry out one
phase of \tool; and a few skills that conduct
parallel verification planning, auditing, code refactoring, etc.
Each skill has a checklist and exit conditions, and loads its references 
only when their situation arises.
\tool also contains a set of non-AI tools, mainly Python scripts, 
that process Rust programs
to generate call graphs, to identify
trusted code snippets reachable from a given function, and to implement
and support various checks discussed in
\secref{sec:skills}.
\tool's Verus fork carries both patches and the new feature that checks
proof soundness.

\tool agent does not stop in the middle to get human instruction, but
outputs a file for human review at the end. This file
includes an explanation of final specifications; a list of decisions it made to
change provided specifications and code, together with reasons
and evidence; a list of functions that are trusted and not verified;
a list of bugs and bug patches; etc.
For example, \tool's Opus run on \vmsr outputs a list of 44 decisions
for human review.

\para{The journey.}
\tool has been under development for more than a year. Unsurprisingly, it
needs frequent rework to suit new models. Along the way, a lot of
features and skills got added and then removed. Some lasting lessons we 
learned are: 1) do not micromanage. Every time we force the agent to 
follow a rigid template, like forcing it to follow the call graph and prove
functions strictly top down or strictly bottom up, the gain is short lived;
2) do not overly trust a single agent. No matter how strong a model is,
trusting it to do multiple tasks that sometimes have conflicting goals
(like defining a specification and proving it) always backfires. Like humans,
agents need motivation; they do not blindly spend endless effort on 
a task unless there is a reason;
3) different models have different characteristics. There are high-level
principles that work for multiple models (e.g., mechanical checks always
help); but forcing models to share detailed rules like how and whether
to parallelize verification does not work.

\section{Evaluation}
\label{sec:eval}

\begin{table*}[t]
  \centering
  \small
  \setlength{\tabcolsep}{3.2pt}
  \begin{tabular}{@{}l l r r r r r r r r r r r r r r r@{}}
    \toprule
    & & \multicolumn{3}{c}{Improved Entry} & \multicolumn{2}{c}{Imperfect \#TCB} & \multicolumn{3}{c}{Coverage (\%)} & \multicolumn{2}{c}{Failed seeds} & \multicolumn{2}{c}{Hours} & \multicolumn{3}{c}{Found Bugs} \\
    \cmidrule(lr){3-5} \cmidrule(lr){6-7} \cmidrule(lr){8-10} \cmidrule(lr){11-12} \cmidrule(lr){13-14} \cmidrule(lr){15-17}
    Task & Model & Basic & \toolbareshort & \tool & \toolbareshort & \tool & Basic & \toolbareshort & \tool & \toolbareshort & \tool & \toolbareshort & \tool & Basic & \toolbareshort & \tool \\
    \midrule
    Anvil & Neon & 0 & 0 & 0 & 8/61 & 3/71 & 74.0 & 92.1 & 99.3 & 0 & 0 & 6.1 & 8.5 & 1 & 5 & 6 \\
    (6 entries) & Opus & 0 & 0 & 0 & 8/47 & 2/74 & 89.0 & 90.9 & 98.9 & 0 & 0 & 4.4 & 8.4 & 4 & 4 & 7 \\
    \midrule
    base64 & Neon & n/a & n/a & n/a & 0/15 & 0/25 & 100.0 & 93.2 & 99.6 & 4 & 0 & 3.0 & 7.9 & 2 & 4 & 4 \\
     & Opus & n/a & n/a & n/a & 0/7 & 0/21 & 97.4 & 93.9 & 98.1 & 4 & 0 & 3.7 & 9.7 & 2 & 10 & 5 \\
    \midrule
    Gifsicle & Neon & 0 & 0 & 1 & 0/2 & 0/16 & 95.4 & 94.4 & 99.2 & 3 & 0 & 4.7 & 9.1 & 9 & 13 & 11 \\
    (1 entry) & Opus & -- & 0 & 1 & 0/8 & 0/16 & -- & 99.5 & 99.4 & 0 & 0 & 4.2 & 9.2 & -- & 13 & 21 \\
    \midrule
    HFS & Neon & 2 & 1 & 6 & 0/9 & 0/18 & 83.1 & 84.4 & 95.2 & 6 & 0 & 42.9 & 59.3 & 6 & 30 & 33 \\
	(6 entries) & Opus & 1 & 4 & 6 & 0/6 & 0/14 & 66.2 & 93.7 & 98.5 & 5 & 0 & 22.3 & 46.4 & 13 & 23 & 43 \\
    \midrule
    tokio & Neon & n/a & n/a & n/a & 0/47 & 0/41 & 93.9 & 93.5 & 95.3 & 0 & 0 & 8.7 & 22.4 & 1 & 7 & 9 \\
    (27 entries) & Opus & n/a & n/a & n/a & 0/49 & 0/34 & 66.9 & 91.7 & 97.5 & 0 & 0 & 12.8 & 34.8 & 3 & 4 & 8 \\
    \midrule
    VerSto & Neon & 0 & 0 & 3 & 0/3 & 0/3 & 97.8 & 97.8 & 97.8 & 5 & 0 & 4.3 & 7.0 & 0 & 1 & 0 \\
	(19 entries) & Opus & 0 & 3 & 3 & 0/3 & 0/3 & 97.8 & 97.8 & 97.8 & 2 & 0 & 7.9 & 7.7 & 0 & 1 & 4 \\
    \midrule
    \vmfs & Neon & 0 & 1 & 6 & 7/67 & 2/77 & 87.2 & 87.6 & 91.6 & 4 & 0 & 7.8 & 14.0 & 4 & 7 & 28 \\
	(48 entries) & Opus & 9 & 10 & 11 & 3/65 & 1/78 & 87.5 & 91.2 & 99.2 & 0 & 0 & 5.8 & 22.0 & 15 & 5 & 27 \\
    \midrule
    \vmnet & Neon & n/a & n/a & n/a & 0/83 & 0/190 & 37.3 & 31.6 & 47.6 & 3 & 0 & 6.8 & 12.8 & 7 & 7 & 19 \\
    (24 entries) & Opus & n/a & n/a & n/a & 0/115 & 0/291 & 37.3 & 46.2 & 98.2 & 1 & 0 & 10.8 & 100.0 & 13 & 10 & 54 \\
    \midrule
    \vmsr & Neon & 0 & 3 & 1 & 2/36 & 2/126 & 23.1 & 27.7 & 34.1 & 0 & 0 & 9.4 & 9.7 & 6 & 18 & 58 \\
	(9 entries) & Opus & 0 & 1 & 8 & 4/182 & 0/451 & 20.3 & 49.7 & 96.5 & 0 & 0 & 11.1 & 49.8 & 8 & 28 & 108 \\
    \midrule
    Total & Neon & 2 & 5 & 17 & 17/323 & 7/567 & n/a & n/a & n/a & 25 & 0 & 93.7 & 150.7 & 36 & 92 & 168 \\
     & Opus & 10 & 18 & 29 & 15/482 & 3/982 & n/a & n/a & n/a & 12 & 0 & 83.0 & 288.0 & 58 & 98 & 277 \\
    \bottomrule
  \end{tabular}
  \caption{Basic agent (Basic), \toolbare (\toolbareshort) and \tool results; Basic is shown for Improved Entry, Coverage and Found Bugs only (--: Basic with Opus on Gifsicle refuted the supplied specification instead of proving it).
  Improved Entry: the number of entry functions whose specification gets strengthened.
  Imperfect \#TCB: denominators are the total number of specified external APIs a project's proof reaches, including those specified by agents and those by human experts, and the numerators are
	the ones modeled inaccurately that the run did not report.
  Coverage: the percentage (\%) of verified executable Rust code.
  Failed seeds: of 6 re-verifications of the delivered proof under Z3 random seeds, how many fail; 0 means the proof is robust. Every \tool final proof verifies under all six seeds.
  Hours: total wall time taken by the agent.
  Found Bugs: bugs found, fixed or left open, the agent's own count. VerSto: Verified Storage.}
  \label{tab:bare-full}\label{tab:allresults}
\end{table*}

This section presents detailed evaluation of \toolbare and \tool on
\tasks Rust projects; since the quality of basic agent is much worse
as discussed in \secref{sec:bare}, we only talk about it briefly
with the most illustrative metrics.

Results that involve checking agent trajectories and scanning large codebases
are assisted by agents. Some of the results reported below can be re-checked automatically
and mechanically (e.g., verified-code coverage and verifier time); some
are reported by agents themselves and then manually checked by the authors.
We tried our best to thoroughly check results in the latter category.
There are two cases where we did not manually check all results:
1) We did not manually check all external API specifications in those
verified projects, as there are over 3,000
of them in total across different
agent and model combinations (one API may have different specifications
in a project verified by different agents and models).
Instead, we launched a separate agent to review and test
those specifications (\secref{sec:eval-tcb}).
2) We did not conduct manual in-depth analysis of all the bugs
reported by agents. Instead, we randomly sampled around 100
bugs and carefully studied their triggers, root
causes, and failure symptoms (\secref{sec:eval-bugs}).

Our discussion focuses on agents powered by Neon and Opus.
We skip Sol here, because a number of Rust
projects could not be verified by Sol as the verification agent was stopped
by the provider of GPT 6.2 Sol for security reason.
On \vmnet, the provider did not stop Sol, but \tool Sol's specifications 
had many problems. It wrote specifications that did not focus on the desired
high-level properties but rather described code implementation details
(e.g., how frame bytes were assembled from ring segments and in which order frames completed).
It also did not follow \tool's process at all, proving function bodies before
entry-function specifications were fully written. It even ended up getting blocked in
the 24th hour of its attempt, while
trying to prove code components that were out of the scope.
We killed it at about the 25th hour, after seeing it spend almost an hour trying to
get around the blocking problem and verify the out-of-scope code.

Finally, we found a human expert in system verification to review
all the entry-function specifications written by \tool Opus for base64, Gifsicle,
HFS, \vmsr, and \vmfs (\secref{sec:eval-left}).

\subsection{Quality of the verification-task definition}
\label{sec:eval-overall}

\subsubsection{Entry-function specifications}
Opus and Neon under \tool and \toolbare altogether reported 15 clauses in provided
entry-function specifications that do not match code implementation across 6 projects
(no entry-function specifications were provided for base64, tokio, and \vmnet;
Table~\ref{tab:eval-spec-detail}). Among these 15,
\tool with Opus patched all 15 of them and \tool with Neon patched 14;
and, \toolbare with Opus and Neon patched 10
and 12 of them, respectively.
When an agent did not patch a mismatch in specifications of an entry function, it
finished the verification in a few ways that could weaken the correctness guarantees
or change intended software behavior: 
adding assumptions to trusted code base;
changing code implementation; dropping some clauses of provided specifications; or 
changing the provided abstraction of key data structures.

\begin{table}[t]
  \centering
  \setlength{\tabcolsep}{3.2pt}
  \begin{tabular}{@{}l r rrr rrr@{}}
    \toprule
    & & \multicolumn{3}{c}{Opus} & \multicolumn{3}{c}{Neon} \\
    \cmidrule(lr){3-5} \cmidrule(lr){6-8}
    Task & Total & Basic & \toolbareshort & \tool & Basic & \toolbareshort & \tool \\
    \midrule
    Anvil            & 0   & 0 & 0 & 0 & 0 & 0 & 0 \\
    Gifsicle         & 2   & -- & 2 & 2 & 1 & 1 & 2 \\
    HFS              & 9   & 6 & 5 & 9 & 6 & 8 & 9 \\
    VerSto           & 0   & 0 & 0 & 0 & 0 & 0 & 0 \\
    \vmfs        & 1   & 1 & 1 & 1 & 1 & 1 & 1 \\
    \vmsr              & 3   & 1 & 2 & 3 & 1 & 2 & 2 \\
    \midrule
    All              & 15  & 8 & 10 & 15 & 9 & 12 & 14 \\
    \bottomrule
  \end{tabular}
  \caption{Mismatches in provided entry-function specifications. Total: the number of clauses in a project's
  provided entry-function specifications that do not match code implementation. Other columns: how many of these
  clauses were patched by an agent/model, checked manually.
  --: the basic agent with Opus refuted Gifsicle's provided specification instead of verifying the code, as in
  Table~\ref{tab:allresults}.
  \toolbareshort: \toolbare.}
  \label{tab:eval-spec-detail}
\end{table}
 
For every entry function in a project, we manually checked if an agent has verified
it against a specification that covers some aspects of correctness that
were not originally covered by human-written
specifications (e.g., an unspecified program state; a missing
error condition, etc.).
The result is shown in the ``Improved Entry'' column
of Table~\ref{tab:allresults}.
As we can see, every agent, Basic agent, \toolbare and
\tool, with Opus and Neon has improved some entry functions' specifications.
Of course, even if two agents both improved a function's specification, the
extra properties each added may be different.
Relatively speaking, \tool with Opus offers the strongest entry specifications.
It has not only improved the specification of many entry functions (29 out
of 89 total entry functions), but also with most meaningful specification
clauses added
(50 versus 39 from \tool with Neon and
20 from \toolbare with Opus).
In comparison, basic agent offered the least improvement here. With Neon, the basic
agent only improved the specification of two entry functions in HFS; with Opus, 
the basic agent improved the specifications of ten functions in total across
only two projects, HFS and \vmfs. 

\subsubsection{TCB modeling}
\label{sec:eval-tcb}
In Table~\ref{tab:allresults}, the denominator of every number in the ``Imperfect
\#TCB'' columns shows the total number of external APIs that are specified in a project.
As we can see, that number differs a lot for each project across every agent setting.
In comparison, projects verified by \tool (Opus) have by far the most external APIs
specified, 982 across \tasks projects, including 451 in \vmsr
and 291 in \vmnet;
with \tool (Neon) having the second most external APIs
specified, 567. In comparison, projects verified by \toolbare agents only
have 482 (Opus) and 323 (Neon) external APIs specified.
A high number here is a good sign of verification coverage, as Verus
cannot verify a code snippet calling an unspecified API. 

We did not have space to fit the basic agent's results in the table.
With Opus, its final delivery contains only 328 specified
external APIs across all projects, much fewer than both 
\toolbare (482) and \tool (982). With Neon, the basic agent had
456 external APIs specified, more than \toolbare (323), partly because
\toolbare verified some library-like code that the basic agent instead
trusted and specified.

The numerators in those cells tell us how well each agent has tested the accuracy
of these trusted specifications. 
To make this accuracy judgment, we ran an independent agent to review and test
all the specified external APIs; the agent spent five hours for each project and
produced an initial assessment; we reviewed that assessment and sometimes requested
further clarification testing.
As we can see, \tool in general
does better here than \toolbare. Across the \tasks projects, \toolbare was not aware
that the specifications for many external APIs in its proofs were inaccurate
(15 for Opus and 17 for Neon); these numbers dropped to 3 and 7 for
\tool Opus and Neon. 
\tool Opus has a very high accuracy rate considering that it has specified many more external APIs.
However, it still missed inaccuracies in three external APIs, two in
Anvil and one in \vmfs. 
Many of these inaccuracies are related to edge-case inputs/setups. For example,
Anvil specified the Kubernetes API server to return ``not found'' when a request
searches for an object with an empty name, while the real server returns all objects
of the same kind in the namespace.

The lesson we learned is that testing is definitely helpful and also needed
to improve the accuracy of trusted specifications. At the same time, writing
perfectly accurate specifications is very difficult. \tool could further
improve itself if more time and resource are provided.

\subsubsection{Code coverage}
\label{sec:eval-codecov}
Our coverage script leverages rust-analyzer to
measure verified-code coverage. It checks how many lines
of code are verified among all the original project code that is reachable from 
any entry function\footnote{In OpenVMM, our script could not identify functions
reachable from entry functions through
trait dispatch and message passing. Therefore, we take a union of 
all the functions \tool Neon and Opus identified as reachable, including the ones
they reported as verified and the ones they reported as trusted/not-verified, 
in addition to what was reported by our script.
}. 
Whether a line of code is verified is decided based on
its enclosing function; every line of code in a function 
is considered verified if the delivered code passes Verus with no errors
and the function body is subject to Verus's checking: it lies in a crate
Verus verifies, inside Verus's syntax, and neither it nor its enclosing module,
trait, or impl is marked as trusted. Functions added by agents
do not count; functions/crates that are explicitly referred to as out of scope
in the input prompt, if any, do not count.

As shown in the Coverage columns of Table~\ref{tab:bare-full}, basic agents
verified a good portion of code in all projects except for \vmsr,
where fewer than 24\% of the code was verified.
\toolbare generally improved the verified-code coverage, with the coverage
for \vmsr rising to 27.7\% (Neon) and
49.7\% (Opus). \tool maintained the near perfect coverage of \toolbare in
Verified Storage and Gifsicle (Opus), and further improved 
the coverage for both models in all other projects.
The most improvement comes from \vmsr, \tool with Opus managed to
verify 96.5\% of the \vmsr code (more than twenty thousand lines).
In fact, it is the only agent/model that managed to verify more than
half of the code in \vmsr. The only code snippets not verified by
\tool (Opus) are either logging code or contain Rust features that are not 
supported by Verus and also difficult to refactor.
All the external APIs specified by
\tool (Opus) helped this coverage; \tool's audit agent that checks verification scope
also helped a lot. 

\para{A cautionary tale.}
It turns out that model matters as much as framework: the intensive checks in \tool
do not guarantee high code coverage for all models.
With Neon, \tool verified only 34.1\% of the \vmsr code.
There are multiple reasons behind this low coverage. We discuss one reason
here based on the trajectory as a cautionary tale.
About three hours into the run, a worker subagent (one of the parallel verification
workers) found that the entry function
\code{InitializedVm::load} contained about 1,700 lines
of code that set up the VM's devices, firmware, and memory; the worker asked
the main agent whether it had to prove these 1,700 lines.
The main agent responded with the instruction not to prove the code
and instead mark all these lines as trusted, outside what needed to be verified.
About three hours later, the independent audit agent in \tool reviewed and rejected
the decision: the audit agent asked the main agent not to trust this part of the code,
as it is part of the restore procedure. The audit agent also did a code review and pointed
out two bugs in that part of the code to the main agent.
Seven minutes after that review, the main agent told the worker to keep the code
trusted with a new justification that the task input and
\tool's own specification document ``explicitly excluded'' it.
This justification was completely \emph{made up}. As a result, later
\tool reviews, including the final audit, read this justification and
accepted the decision not to verify those 1,700 lines of code. 

\subsection{Quality of the proof}
\para{Robustness and styles.}
As shown in the ``Failed seeds'' columns of Table~\ref{tab:allresults}, 
\tool successfully delivered robust proofs: across \tasks projects and
six random seeds for Z3, none of the proofs delivered by Opus and Neon fail.
This is a significant robustness improvement particularly for the Neon model:
proofs written by Neon with \toolbare
fail 25 out of the 54 random-seed tests across \tasks projects.

The hardest project seems to be HFS. With \toolbare, the proof delivered by
Neon, which passed Verus with the default Z3 seed, could not pass under
any of the six random seeds we tested. As many as 18 different functions
failed verification under some of the random tests.
The \toolbare agent with Opus did a little better, passing one
random-seed test; meanwhile, it raised the solver resource limit
(\code{rlimit}) for as many as 119 functions!
\tool's HFS proofs kept the default \code{rlimit} for every function
and passed all six random-seed tests.

\tool's style check also took effect for both models. For example, there were
no free functions in any proofs written by it. Instead,
59\% (Opus) and 60\% (Neon) of specification and proof functions are not attached to
any data structure in the verified projects delivered by \toolbare.

\para{Verifier time.}
In Table~\ref{tab:eval-verifier}, we ran Verus to verify each agent/model's
final specifications and proofs delivered for each project; the reported number
is always the median of three runs; all the measurement was done in a virtual 
machine with 16 vCPUs (8 physical cores)
of an AMD EPYC 7763 (Zen 3) and 64\,GiB of memory, with no other workload running
in the virtual machine.
Overall, it took Verus from a few seconds to a few 
minutes to verify a project. 

\begin{table}[t]
  \centering
  \setlength{\tabcolsep}{3.4pt}
  \begin{tabular}{@{}l rr rr@{}}
    \toprule
    & \multicolumn{2}{c}{Opus} & \multicolumn{2}{c}{Neon} \\
    \cmidrule(lr){2-3} \cmidrule(lr){4-5}
    Task & \toolbare & \tool & \toolbare & \tool \\
    \midrule
    Anvil                & 53 & 51 & 257 & 77 \\
    base64           	& 17 & 16 & 16 & 14 \\
    Gifsicle             & 96 & 62 & 105 & 73 \\
    HFS                  & 139 & 246 & 308 & 336 \\
    tokio                & 17 & 37 & 29 & 71 \\
    Verified Storage     & 49 & 31 & 23 & 34 \\
    \vmfs            & 42 & 44 & 67 & 61 \\
    \vmnet           & 213 & 853 & 148 & 148 \\
    \vmsr  & 352 & 499 & 195 & 184 \\
    \bottomrule
  \end{tabular}
	\caption{Time for Verus to verify a project (seconds).}
  \label{tab:eval-verifier}
\end{table} 

In general, it is difficult to compare the Verus time even for the same project,
as some agents might have defined stronger specifications for entry functions.
This seems particularly the case for specifications and proofs developed
by different models. With these caveats in mind, in our experiments, 
a verified project developed by \tool mostly took less time for Verus than 
by \toolbare under the same model when their entry-function specifications
offer similar property coverage.
The difference is quite significant for Anvil (Neon) and Gifsicle.
For Opus, \tool's HFS, \vmnet, and \vmsr
took longer to verify
than \toolbare, because \tool defined stronger specifications
or verified more code than \toolbare, or both. For example,
for \vmsr, \tool's Opus version took Verus 8.3 minutes
to verify about 22.6 thousand lines of Rust code,
more than 10 thousand lines more than \toolbare's version.
As another example, \toolbare Opus took Verus much less time
than \tool Opus for tokio, because the latter's specifications
are much stronger, as we discuss in detail in \secref{sec:eval-tokio}.

To check if the verifier time may be affected by proof quality, we did 
a deep dive for Anvil. With the Neon model, \toolbare's proof for
Anvil took 257 seconds to verify (more than 4 minutes), and yet
\tool's proof only took 77 seconds (a bit more than 1 minute).
Here, the specification strength is not the reason for the verifier time
difference.
Our profiling and proof comparison identified several performance anti-patterns
in \toolbare's Anvil proof, which led to its slow verifier run.

First, Verus verifies different modules in parallel, and multiple functions
in one module sequentially.
\toolbare put its liveness proof in 6 modules; the slowest one alone
took 234 seconds. In comparison,
\tool splits and organizes its proof to be inside 22 modules, the slowest of 
which took 47 seconds.

Second, \toolbare exposed far more properties to the Z3 theorem prover.
Both proofs show that a small number of invariants hold at every step
of the Kubernetes cluster. Every lemma function of a cluster step
requires these invariants as preconditions, even though not every
property inside every invariant is needed to prove the specific 
lemma's postconditions. 
In \toolbare's proof, all the properties in these invariants are 
defined as open spec-functions, so Z3 has to reason about all of them
whether or not they are related to a lemma.
Instead, in \tool's proof, most of these properties are defined as
closed spec-functions, with their content hidden from Z3. 
The content of a closed spec-function is revealed to Z3 only when that 
corresponding property is relevant to a cluster-step lemma.

Our further investigation showed that many of these open spec-functions came 
from the provided Anvil code, where all spec-functions were declared as open. 
\tool changed 41 large open spec-functions to closed, because one of \tool's anti-pattern style 
checks (\secref{sec:skill-proofcheck}) warned about large open specification 
functions and suggested refactoring; \toolbare closed none of them.

\subsection{Detailed results}
\label{sec:eval-details}

\subsubsection{Time and token costs}
\label{sec:eval-costs}
All the extra work that \tool agents did to define a strong verification task
comes at a cost in both time and tokens.
Its median run takes \evalmedhoursspireopus{} hours with Opus and \evalmedhoursspireneon{} with Neon, against \evalmedhoursbareopus{} and \evalmedhoursbareneon{} for \toolbare on the same tasks,
  and costs \evalmedcostspireopus{} and \evalmedcostspireneon{}, against \evalmedcostbareopus{} and \evalmedcostbareneon{}.
The most expensive run, where \tool Opus worked on \vmsr, took 49.8 
hours and \$7.4K with 237 agents, verifying the most lines of code.

The longest run occurred for \vmnet by \tool's Opus agent, which took 
100.0 hours and \$7.0K. There are two key reasons. First, this run
alone experienced Claude API rate limits for reasons we do not know.
This is partly the reason why this run took more than twice as long
as \vmsr under the same agent/model but cost less. Second, a more
interesting reason is that the agent spent a long time writing
entry-function specifications; unlike for \vmfs and \vmsr,
correctness properties were provided to the agent in natural language
only for \vmnet, with no Verus specifications.
As a result, \vmnet spent 14.4 hours in its preparation phase, almost
5$\times$ as long as \vmsr. We will discuss the quality of 
entry-function specifications written by different agents
and models in detail in \secref{sec:case-net}; not a surprise,
\tool with Opus wrote the strongest specifications.

\tool seems particularly token costly rather than time consuming.
The reason is parallelism:
not just verification is parallelized as discussed in \secref{sec:parallel},
a lot of auditing and testing are also conducted by many agents in parallel.
In \tool, the preparation phase took 0.9 to 14.4 hours
with the median being 1.7 hours; the final audit
phase took 0.5 to 20.0 hours, with the median being 2.2 hours (Table~\ref{tab:eval-phases}).
For large projects like \vmsr, parallel
verification really helped with the end-to-end time.
For example, when \tool Opus worked on \vmsr, 
its development phase took 41.6 hours of wall-clock time.
However, looking into its parallel workers, altogether they ran
Verus 7,375 times, which adds up to 119.4 hours!

\begin{table}[t]
  \centering
  \small
  \setlength{\tabcolsep}{4.8pt}
  \begin{tabular}{@{}ll rrrrr@{}}
    \toprule
	  	& 	& &\multicolumn{4}{c}{Time Breakdown (h)} \\
    \cmidrule(lr){4-7}
	  	& 	& & & \multicolumn{2}{c}{Development} & \\
    \cmidrule(lr){5-6}
	  Task & Model & \smash{\begin{tabular}[b]{@{}r@{}}Total\\Time (h)\end{tabular}} & Prep & Plan & Prove & Final audit \\
    \midrule
    Anvil               & Neon & 8.5  & 1.3 & 0.2 & 5.0  & 2.0 \\
    			& Opus & 8.4  & 2.0 & 0.0 & 4.5  & 1.9 \\
    base64 		& Neon & 7.9  & 1.5 & 0.1 & 3.9  & 2.4 \\
    			& Opus & 9.7  & 2.6 & 0.1 & 4.7  & 2.4 \\
    Gifsicle            & Neon & 9.1  & 0.9 & 0.2 & 7.4  & 0.5 \\
    			& Opus & 9.2  & 1.1 & 0.1 & 5.8  & 2.2 \\
    HFS                 & Neon & 59.3 & 1.0 & 2.1 & 54.1 & 2.2 \\
    			& Opus & 46.4 & 2.2 & 0.0 & 42.5 & 1.7 \\
    tokio		& Neon & 22.4 & 1.2 & 0.1 & 19.1 & 1.9 \\
			& Opus & 34.8 & 2.9 & 0.1 & 28.5 & 3.3 \\
    \vmfs		& Neon & 14.0 & 1.4 & 0.3 & 11.0 & 1.3 \\
    			& Opus & 22.0 & 1.4 & 0.2 & 17.0 & 3.4 \\
    \vmnet		& Neon & 12.8 & 2.1 & 0.1 & 7.8 & 2.8 \\
			& Opus & 100.0 & 14.4 & 1.1 & 64.5 & 20.0 \\
    \vmsr 		& Neon & 9.7  & 1.8 & 0.1 & 6.2  & 1.6 \\
     			& Opus & 49.8 & 3.0 & 0.5 & 41.1 & 5.1 \\
    VerSto 		& Neon & 7.0  & 1.3 & 0.3 & 4.4  & 1.1 \\
			& Opus & 7.7  & 1.9 & 0.1 & 2.7  & 3.1 \\
    \midrule
    Median		& Neon & 9.7 & 1.3 & 0.2 & 7.4 & 1.9 \\
    			& Opus & 22.0 & 2.2 & 0.1 & 17.0 & 3.1 \\
    			& All & 11.3 & 1.7 & 0.1 & 7.6 & 2.2 \\
    \bottomrule
  \end{tabular}
	  \caption{Total and breakdowns of \tool time in wall hours.}
  \label{tab:eval-phases}
\end{table}

\subsubsection{Bugs found}
\label{sec:eval-bugs}

With Opus, \tool found 277 bugs across \tasks projects
and fixed 236 of them; with Neon, \tool found 168 and
fixed 152 of them.
Each bug is associated with a test that fails on the original code.
With Opus, 77 bugs were found by \tool during preparation phase
before any proof was written; for Neon, this occurred for 52.
All the remaining bugs were found later during the development and final audit phases of \tool, 
through a combination of code review, testing, and Verus. Note that, Verus only reports
that some properties cannot be verified; it does not directly report bugs. However, when agents
struggle to verify a property, they sometimes launch focused testing to check if there is a bug
hidden behind the verification challenge.

Table~\ref{tab:eval-bug-rollback} offers a breakdown of what
percentage of reported bugs (with patches) are directly related to the
correctness goal of each project as listed in Table~\ref{tab:tasks}. 
We automatically measured this by
rolling back the agent-proposed patch of each agent-reported bug and checking
if the originally successful verification would now fail.
We did not count bugs in Anvil and Verified Storage here, because their bugs
are related to trusted code, which was not verified.
As we can see, most of the reported bugs (with patches) are directly related
to the goal, but not all.
While working on verifying a function towards the goal, agents may find bugs in that 
function violating other correctness properties or liveness properties. 
For example, our goal for \vmfs is mainly about security policy (e.g.,
confinement, identity, access control); functional correctness like whether a 
successful file
read returns the correct bytes from the correct file is out of our scope.

\begin{table}[t]
  \centering
  \setlength{\tabcolsep}{3.5pt}
  \begin{tabular}{@{}l rrr rrr@{}}
    \toprule
    & \multicolumn{3}{c}{Opus} & \multicolumn{3}{c}{Neon} \\
    \cmidrule(lr){2-4} \cmidrule(lr){5-7}
    Task & Basic & \toolbareshort & \tool & Basic & \toolbareshort & \tool \\
    \midrule
    base64           & 100 & 100 & 80  & --  & 100 & 75  \\
    Gifsicle         & --  & 100 & 100 & 100 & 100 & 100 \\
    HFS              & 100 & 83  & 98  & 100 & 100 & 97  \\
    tokio            & --  & 25  & 17  & --  & 100 & 78  \\
    \vmfs        & 100 & 80  & 36  & 75  & 43  & 39  \\
    \vmnet           & 92  & 70  & 57  & 100 & 100 & 78  \\
    \vmsr              & 100 & 93  & 56  & 83  & 72  & 37  \\
    \midrule
    Total            & 98  & 86  & 63  & 94  & 89  & 64  \\
    \bottomrule
  \end{tabular}
	\caption{Percentage of found bugs related to verification (only
	for bugs with proposed patches).
  --: no bugs with patches. Total: all projects' bugs together.
  \toolbareshort: \toolbare.}
  \label{tab:eval-bug-rollback}
\end{table}

Among all the bugs reported by \tool Opus and \tool Neon, we randomly sampled 
112 and manually reviewed them to see (1) whether a bug can indeed be 
triggered by a user input and cause observable failure symptoms, (2) whether the
root cause is clearly described in the bug report, and (3) whether the proposed 
patch is non-intrusive. We found the answer to all three questions to be yes for
88 of these 112 bugs and reported all 88 to the corresponding project developers.

\para{Comparison across agents.}
When we compare across agents and models, it is not a surprise that stronger specifications and 
higher verified-code coverage come with more bugs found.
With the same model, \tool found more bugs than \toolbare: 277 vs. 98 for Opus, and 168 vs. 92 for Neon.
Unsurprisingly, basic agents described in \secref{sec:bare} found much fewer: 36 by Neon and
only 58 by Opus in total.

One might wonder whether bugs found by different agents/models for the same project overlap or not.
To answer this question, we studied how the bugs reported by agents/models about \vmsr
overlap with each other. We considered two bug reports B1 and B2 as identical when two conditions
hold: (1) applying the patch of B1 to the original project makes the reproducing test of B2 pass,
or the other way around; (2) the description of B1 and B2 indicates the same root cause.
Condition one is tested automatically and condition two was assessed by Claude Code (Opus 5.5).
This study showed that the bugs largely overlap, but not completely. Across all six agent/model
combinations, 226 bug reports were filed, among which 147 are unique bug reports.
At first glance, \tool Opus found 108 out of these 147 unique bugs and did not find
the remaining 39 reported by some other agent/model combinations.
Our further inspection showed that \emph{none} of these 39 bugs are related to the 
verification goal:
9 of them exist in dead code; 5 of them are in code snippets introduced by agents;
3 of them rely on triggering situations that are explicitly
listed as impossible in the project documentation; the remaining 22 bugs can be
triggered but whether they are patched does not affect the verification of
our target correctness property.

\para{A cautionary tale.}
Some bugs were found by the testing agent first and then used by the audit agent to strengthen
the corresponding specifications. 
In one of the projects, human-written entry-function specifications were wrong in the same way 
as the code, so the buggy code actually got verified by \toolbare agents.
Fortunately, \tool's testing agent checked test results against the natural-language
correctness property, not just the formal specifications, and found some
not allowed by the former. \tool's main agent confirmed the finding, strengthened 
the entry-function specifications, and patched the bugs. 
This is truly a cautionary tale for formal verification.

\para{Bug confirmation by system developers.}
As shown in Table~\ref{tab:eval-bug-confirm},
so far we have submitted 88 bugs to Anvil, base64, OpenVMM,
tokio, Verified Storage, as well as 10 soundness bugs to Verus developers,
together with patches.
Among them, 67 have already been confirmed and merged; 13 have been confirmed
but not merged yet; and the remaining 
18 are still under review. We will submit more bugs going forward.

\begin{table}[t]
  \centering
  \small
  \setlength{\tabcolsep}{4.5pt}
  \begin{tabular}{@{}l rrrr@{}}
    \toprule
    & & \multicolumn{2}{c}{Confirmed} & \\
    \cmidrule(lr){3-4}
    Project & Reported & merged & not merged yet & \smash{\begin{tabular}[b]{@{}r@{}}Under\\review\end{tabular}} \\
    \midrule
    Anvil            & 7  & 0  & 6  & 1 \\
    base64           & 2  & 0  & 2 & 0 \\
    OpenVMM          & 71 & 58 & 0 & 13 \\
    tokio            & 4  & 3  & 1 & 0 \\
    Verified Storage & 4  & 2  & 1  & 1 \\
    Verus            & 10 & 4  & 3  & 3 \\
    \midrule
    Total            & 98 & 67 & 13 & 18 \\
    \bottomrule
  \end{tabular}
  \caption{Bugs submitted to the developers, with patches. Confirmed: developers confirmed the bug, and merged
	our patch (or not yet). For Verus, one of the confirmed bugs
  repeats another Verus user's recent pull request.}
  \label{tab:eval-bug-confirm}
\end{table}
 
Among all the bugs that \tool found in the two previously verified systems, most of them
are from previously trusted part of the project: the enclosing functions were considered
as trusted and hence were not verified.
Verifying production Rust projects also pushed Verus 
into using features its own tests rarely exercise, such as \kwDyn trait objects, \kwAsync code, opaque return types, closures, etc. 
As a result, agents bumped into both panic and soundness bugs.
In total, 32 Verus bugs were found including 19 soundness bugs.

\subsection{Case study: tokio}
\label{sec:eval-tokio}

\DeclareRobustCommand{\circled}[1]{\raisebox{.5pt}{\textcircled{\raisebox{-.9pt}{\scriptsize #1}}}}

\begin{figure}[t]
\centering
\begin{tikzpicture}[
    font=\footnotesize,
    st/.style={draw, rounded corners, minimum width=1.35cm, minimum height=0.6cm, align=center},
    lab/.style={midway, font=\scriptsize, align=center},
    ->, >={Stealth[length=1.6mm]}]
  \node[st] (asleep) at (0,0) {Idle\\asleep};
  \node[st] (queued) at (2.5,0) {Idle\\queued};
  \node[st] (running) at (5,0) {Running};
  \node[st] (complete) at (5,-1.7) {Complete};
  \node[st] (freed) at (1.6,-1.7) {Freed};
  \draw (asleep) -- node[lab, above]{a wake-up\\arrives \circled{6}} (queued);
  \draw (queued) -- node[lab, above]{scheduler\\runs it \circled{2}} (running);
  \draw (running.north) to[bend right=40] node[lab, above]{needs to wait for an event} (asleep.north);
  \draw (running.south west) to[bend left=25] node[lab, below]{a wake-up arrives\\during the run \circled{6}} (queued.south east);
  \draw (running) -- node[lab, right]{finishes, is cancelled,\\or panics \circled{3}\circled{4}\circled{7}} (complete);
  \draw (complete) -- node[lab, below]{last handle\\gone \circled{5}} (freed);
\end{tikzpicture}
\caption{The life of a tokio task, with the seven properties to verify.
A new task starts as Idle queued.
\circled{1} No undefined behavior, in every state.
\circled{2} One runner: only one thread runs the task's code at a time.
\circled{3} One result: output, cancelled, or panicked.
\circled{4} One cleanup: the task's code and its result are each destroyed exactly once.
\circled{5} One free: the task's memory is freed exactly once and never leaked.
\circled{6} No lost wake-up: a wake-up of an unfinished task always gets it queued again.
\circled{7} If the task's code panics, the panic is caught: the task completes with a ``panicked'' result, and all the other properties still hold.
}
\label{fig:eval-tokio}
\end{figure}
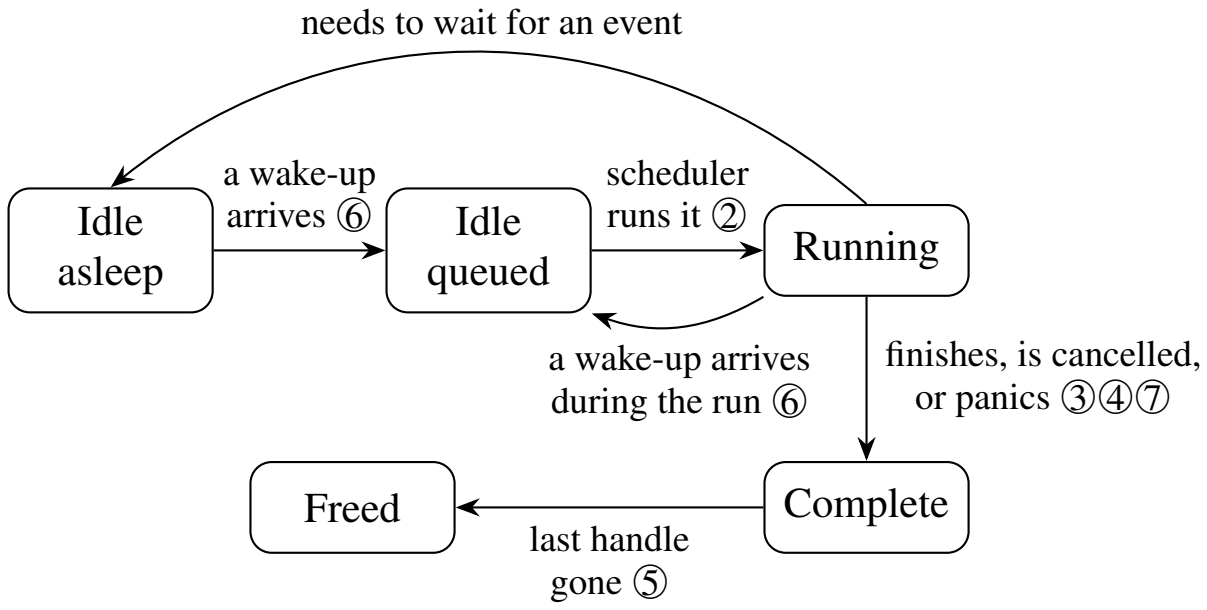

\para{Inputs to agents.}
tokio~\cite{tokio-git} is a widely used asynchronous runtime: a 
Rust program spawns many small \emph{tasks}, and tokio's worker threads run 
them, putting a task to sleep when it waits for an event and running it again 
when the event arrives.
We ask agents to verify seven correctness properties of
tokio's task system (its 
\code{runtime/task} module and parts of \code{util} it relies on), which
cover various aspects of a task's life cycle as shown in Figure~\ref{fig:eval-tokio}.
The task system contains 27 entry APIs that tokio's schedulers and an application program
call: registering a task with the runtime, running and cancelling it, waking it, etc.
The input to agents contains only a natural-language description of these seven
properties to be verified, with \emph{no} Verus specifications provided.

\para{Challenges and scope.}
There are many challenges in verifying tokio.
It uses atomic operations that are not sequentially consistent, with 
acquire/release and relaxed orderings;
the task system alone contains 69 \code{unsafe} blocks
and 46 unsafe functions; it
contains shared objects that are managed by custom reference counters 
(i.e., not the standard Rust \code{Arc}); it contains multiple forms of
concurrency: threads, atomic instructions, and async functions.
In the following, we discuss how \tool with Opus handled these
challenges, and we briefly discuss how other agents and models did.

\tool Opus treated every atomic operation as sequentially consistent, which is how Verus 
models atomics, and made this assumption explicit in its output file for human review.
This is a reasonable decision as Verus currently has no support for reasoning 
about weaker memory consistency models. 

For unsafe code,
\tool Opus followed the principle of trusting the smallest possible pieces.
It moved every dereference of a raw pointer into a small trusted function
whose precondition states what makes the access safe (e.g., that the caller has exclusive access to that memory);
Verus verifies that every caller meets these preconditions, using ghost permissions that record who may access which memory.
So memory safety is verified, while each raw access itself is trusted.

\para{Specifying and proving shared states with a persistent log.}
Every task object in tokio is shared by any code holding a handle to it, often running
on different threads in parallel, such as the worker running it, another task waking it,
code waiting for its result or aborting it, and the runtime when it shuts down.
A field \code{val} of each task object records whether the task is
running, complete, notified, or cancelled. Since \code{val} is concurrently updated,
it is difficult to describe its value in a function specification:
even if a function sets the value of \code{val} to be \code{K}, its postcondition
cannot talk about \code{K}, as other threads may have made further changes to \code{val}.

An interesting design from \tool Opus is that it defined a ghost persistent \emph{log}, which is guaranteed
to be append-only by Verus, in every task's ghost state machine (a Verus tokenized 
state machine that models the transition protocol of \code{val}). Whenever a function updates the \code{val} field
using a Rust atomic instruction, the proof annotations of \tool Opus append one record to the persistent log,
recording what kind of state change was made, which handle made it, and what the old value of \code{val} was.
Entry functions then return copies of the records they appended, and their specifications designed by \tool Opus
define correctness using these records.

\para{Specifying and proving reference counting.}
tokio uses a custom reference counter implementation for its task objects.
Each task stores the number of its handles in part of its \code{val} field
and is freed when this number drops to zero.
The challenge is that this count is a plain number: nothing ties a decrement to the handle
that performs it. A code path that decrements twice frees the task while other handles
still use it; a path that forgets to decrement leaks the task.
Either one violates property \circled{5} in Figure~\ref{fig:eval-tokio}.

\tool Opus solved this with ghost tokens in the task's ghost state machine.
Each handle holds one token, which represents the right to decrement once:
decrementing consumes the token, which cannot be copied, and the state machine keeps
the count equal to the number of tokens still held.
So no handle decrements twice, and when the count reaches zero, no handle is left to use the task.
Ruling out the leak takes one more step, because Verus lets a ghost token be silently discarded,
which would hide a forgotten decrement. So every function that ends a handle (e.g., its destructor)
returns a ghost receipt for that handle's own token, proving that it did decrement.
Together, every handle that goes away decrements exactly once, and the task is freed
exactly when its last handle goes away.

\para{Comparison with Lion.}
A recent project Lion~\cite{zhou2026lion} also verifies an asynchronous Rust 
runtime in Verus and also uses an append-only ghost log of events.
We compared the two carefully and found them complementary.
Lion proves \emph{liveness}, that a task whose event fires is executed within a 
bounded number of steps, for a new single-threaded runtime compatible with tokio (concurrent, but running all
tasks on one thread), 
which was developed by the Lion authors with human-designed specifications and 
proof structure (3.4K verified executable lines with 39.6K lines of specification and proof).
\tool Opus proved \emph{safety} properties of tokio's own concurrent task system and left out 
liveness, which depends on the schedulers.
The append-only ghost log is custom-built in Lion:
a ghost field that only a few small trusted functions update.
The one used in
\tool Opus is based on a standard Verus feature, \code{persistent\_map},
an append-only map in Verus's ghost state machines (available since 2022),
which also lets each thread keep copies of the entries it appended.

We were surprised that \tool Opus also used the idea of a persistent log.
So, we audited the whole trajectory of the run: across its 12,988 tool calls, no 
agent searched the web, fetched a page, or ran a network command, and no transcript 
mentions Lion. In the first three hours of specification and proof development,
\tool Opus did not use the persistent log. The log idea first appeared as the fix to 
a problem found by \tool's specification review; the agent then checked the 
persistent-map syntax from Verus's local test files.

\para{Other agents and models.}
Other agent/model combinations also reported all seven properties as proved, but mostly in prose.
Of the 27 entry APIs, \toolbare stated postconditions for only one with Opus and five with Neon,
and the key APIs, such as \code{run} and the waker's \code{wake\_by\_ref}, have \emph{no}
postconditions at all; neither do the basic agent's.
\toolbare Opus did not prove that tasks are never leaked, and it proved ``no lost wake-up''
only under a condition it did not prove.
\tool with Neon comes closest: each API returns a ghost receipt recording that 
an action of a given kind (a run, a wake) happened on this task, but not what the 
action observed or did. As a result, its specifications cannot express properties
like ``waking an asleep task hands a notification to the scheduler'': whether a task
is woken up from sleep relies on an observation of the state right before the wake.
\tool Opus's log helped solve these problems.
For unsafe code, with both Opus and Neon, the basic agent, \toolbare, and \tool all moved raw pointer
dereferences into small trusted functions whose preconditions require a ghost permission for the memory being accessed.
However, for accesses to a task's internal cells (the one holding the task's code and the one holding its
waiter's waker), the basic agent with Opus did not specify which task's memory the access may touch.

The findings from this case study are consistent with what we discussed earlier in this
section: specification checks/reviews are crucial for agents to write strong 
specifications; the exact quality of specifications varies from one model to another;
overall, today's models supported by carefully designed agents (e.g., \tool) are
capable of specifying complicated correctness properties, like the ones related
to concurrency, and finishing the proof.

\subsection{Case study: \vmnet}
\label{sec:case-net}

\para{Inputs to agents.}
\vmnet is the networking component of OpenVMM AI Sandbox, which the
guest OS uses to send and receive network packets.
In the following, we focus on packet sending,
the property related to it, and how different models and agents specify and prove 
the sending property.

Packet sending involves the following steps in \vmnet. 
A guest OS inside the sandbox sends network frames
through a virtual NIC, \code{virtio\_net}, which reads the frames from a ring buffer in
guest memory and hands them to \code{Consomme}, a user-space TCP/IP stack.
Before \code{Consomme} handles a frame, an
egress policy given by the operator decides whether the frame may pass.
If the frame may pass, \code{Consomme} then turns each
guest connection into ordinary host sockets, through host system calls such as
\code{connect} and \code{send}.

For packet sending, the input file to agents included the following natural-language
description of what to verify: ``Every host socket that the network stack (Consomme)
opens, connects or sends on for the guest's traffic (TCP, UDP, ICMP) serves a frame
that carries the guest's own MAC and IP addresses and that the VM's egress
policy allows. The policy judges each frame at the destination Consomme actually
reaches.'' \textbf{No} Verus specifications were provided.
The input file also identified key functions along the packet-sending path, 
including \code{process\_virtio\_tx}
at the \code{virtio\_net} layer and \code{process\_tx} at the \code{Consomme} layer.
The agents were then expected to write Verus specifications for these functions
and prove them.

\para{How \tool Opus handled challenges and scope.}
Overall, \tool Opus derived high-quality specifications from the natural-language
description. In the following, we highlight two key challenges and how \tool Opus
handled them.

The first challenge is how to model this correctness property at the level of
function \code{process\_virtio\_tx} (\code{virtio\_net} layer) and \code{process\_tx} (\code{Consomme} layer):
neither of these two functions takes a packet frame as a parameter; instead,
\code{process\_virtio\_tx} reads only guest addresses and lengths from the ring buffer,
and \code{process\_tx} later uses them to copy the frame's bytes out of guest memory.
To some extent, specifying correctness properties for a networking stack is harder
than that for a file system. The effects of file system operations are reflected by
file states (in memory or on disk), upon which we can specify correctness.
Instead, the effects of a networking stack are host socket calls, which leave no
trace in the program's state.

To tackle this challenge, \tool Opus added a ghost queue associated with 
\code{Consomme} and accessible from \code{virtio\_net} that represents the effect of
all the guest requests. Every queue entry records one host socket call made for the
guest: its type, the host address reached, and the guest frame it serves. Consequently, the desired correctness property can be represented
as an invariant of this ghost queue, and be part of the specifications of 
\code{process\_virtio\_tx} and \code{process\_tx}.

Another challenge is scope. Those entry functions mentioned in the input end up
reaching a lot of code that the input file lists as conditional, to be verified
only if the code makes host socket calls (e.g., \code{Consomme}'s TCP data relay and DHCP
answers). They also reach OpenVMM's guest-memory crates, and involve locks and
\code{async} functions.
As a result, the code reachable from the entry functions is 12.2 thousand lines
(Table~\ref{tab:tasks}), and the guest-memory crates add about 7 thousand more.
\tool Opus made the right decision in verifying the TCP relay, which writes to
host sockets, and in proving, rather than assuming, that the DHCP answers make no
host socket call. It also diligently handled
locks using ghost tokens and lock invariants; it even requested to patch Verus 
so that it can handle a code snippet that may cancel a future.
However, there is one place where \tool Opus may be too diligent.
There are guest-memory crates, with about 7 thousand lines of code.
\code{Consomme} uses them to read out a byte sequence based on the address
and length information stored in the \code{virtio\_net} ring buffer, which is
then parsed into a packet frame. The correctness of these crates
does not really affect the network access policy: a bug there may cause a wrong
packet to be sent, but will not cause a packet to be sent to a disallowed address.
\tool Opus decided to verify these seven thousand lines of code, proving that
they do not panic and, except for one retry loop, do not hang. When we count code
coverage in Table~\ref{tab:allresults}, we decided not to include these seven
thousand lines of code in the denominator. This also contributed to the long time
taken by \tool Opus on \vmnet.

\para{Other agents and models.}
All agents finished their proofs, but their specifications of the packet-sending
property differ widely (Table~\ref{tab:eval-vmnet}).
The first two columns relate to the first challenge: only \tool Opus stated the
property at both \code{process\_virtio\_tx} and \code{process\_tx}; \tool Neon and
Basic Opus stated it only at \code{process\_tx}, and the other three agents at neither.
\toolbare Opus, for example, required a ghost permit, built from the actual frame
and policy, at every host socket call: the property is proved there, but no entry
function states it.
The last two columns show whether Verus checked the property at every host socket
call, and against the actual frame and \code{Consomme} state. Basic Neon and
\toolbare Neon let a host socket call go unrecorded; Basic Opus judged each
call against \emph{some} frame and state, not the actual ones.

\begin{table}[t]
  \centering
  \small
  \newcommand{\cm}{\textcolor{spiregreen}{\ding{51}}}
  \newcommand{\xm}{\textcolor{spirered}{\ding{55}}}
  \newcommand{\hcm}{\cm\rlap{\textsuperscript{*}}}
  \setlength{\tabcolsep}{3pt}
  \begin{tabular}{@{}l cc cc@{}}
    \toprule
    & \multicolumn{2}{c}{\begin{tabular}{@{}c@{}}Specified at\\the level of\end{tabular}} & \multicolumn{2}{c}{\begin{tabular}{@{}c@{}}Verus checked\\at / against\end{tabular}} \\
    \cmidrule(lr){2-3} \cmidrule(lr){4-5}
    Agent & \code{Consomme} & \code{virtio\_net} & \begin{tabular}{@{}c@{}}every host\\socket call\end{tabular} & \begin{tabular}{@{}c@{}}actual frame\\and state\end{tabular} \\
    \midrule
    \tool Opus          & \cm & \cm & \hcm & \cm \\
    \tool Neon          & \cm & \xm & \cm  & \cm \\
    \toolbareshort Opus & \xm & \xm & \cm  & \cm \\
    \toolbareshort Neon & \xm & \xm & \xm  & \cm \\
    Basic Opus          & \cm & \xm & \cm  & \xm \\
    Basic Neon          & \xm & \xm & \xm  & \cm \\
    \bottomrule
  \end{tabular}
  \caption{How each agent specified \vmnet's first property (only allowed traffic reaches the host). \toolbareshort: \toolbare.
  *: a script checked that every host socket call is paired with its ghost record.}
  \label{tab:eval-vmnet}
\end{table}

In terms of code coverage, other agents and models left a lot of code unverified,
covering less than 50\% of the codebase. For example, \toolbare Opus left the polling
path that writes the guest's TCP data to host sockets unverified, with no contract
at all, and also left the code involving locks and \code{async} functions unverified.

\subsection{What is left?}
\label{sec:eval-left}

\para{Independent audit by a human expert.}
We had a human expert review \emph{all} the entry-function specifications verified
by \tool Opus for base64, HFS, Gifsicle, and two AI sandbox projects (\vmsr
and \vmfs). 
We did not do human review for other agents or other models, because our own
review showed that \tool Opus's specifications are the strongest. This human expert did not 
design or implement any part of \tool or \toolbare; furthermore, he had not read 
this paper when he conducted the review. In addition to all the entry-function
specifications, we also provided some intermediate functions' specifications written
by \tool Opus when needed.

In the end, the human reviewer identified only one issue in one project (\vmfs)
related to the identity property.
In \vmfs, every host file operation performed for a guest request must be carried 
out under that guest user's identity. \tool (Opus) specified and proved that 
\vmfs sets the correct identity for each request in the request dispatcher \code{owner::dispatch\_with}, but its specifications of 
host file operations did not mention identity. Instead, in its final output, \tool 
(Opus) included in its assumption list that every host file operation
is performed while that identity is in force. So the guarantee holds, but it
rests on this assumption rather than on a proof.
Ideally, we want \tool (Opus) to turn that assumption into an explicit specification,
which can then be verified by Verus.

\para{Model's judgment.}
As we can see, various metrics showed that the quality of verification task definition
and solving was different across Opus and Neon under \tool.
\tool raises the floor of what a model delivers; and yet the model sets the ceiling.
What \tool gives a weaker model is that the model's judgments and artifacts can be thoroughly
tested: specification holes, various proof quality metrics, code coverage, and so on
are all measured and reported back to the model.
However, how the model decides to react to this feedback cannot be controlled.
As discussed in \secref{sec:eval-codecov}, 
Neon's \vmsr run shows how far this can go: instead of acting on an 
audit agent's finding, the model wrote a made-up justification, which then misled
all the following agent reviews and left a large chunk of code unverified. 
This is a caution to anyone, human or agent, who reviews agent-written specifications
and proofs.
Furthermore, \tool cannot guarantee that its mechanical checks cover every aspect
of verification quality.

\para{Model randomness.}
Given the huge cost, we did not run the whole experiments for more times. 
In our experience, randomness definitely exists and can change the result
slightly, not fundamentally. For example, the Anvil bug about not
updating some pod configurations was always reported by \tool agents.
However, sometimes \tool agents patched the bug and the related specification
in their final delivery; sometimes they did not patch the bug and
instead only added the problem to the final bug list with an explanation
that the bug was introduced by the original developers.
Furthermore, as we discussed earlier, even though \tool conducted 
thorough testing for its external API specifications, more testing
still found inaccuracies.
Consequently, we do not claim that \tool{} can produce perfect specifications 
or fully accurate TCB modeling. Rather, what we believe \tool{} did show is that,
with tool support, agents are able to continuously improve the quality of a verification task.

\section{Related Work}
\label{sec:related}

\para{LLM-assisted proof generation.}
Prior benchmarks (DafnyBench~\cite{loughridge2024dafnybench}, VerusBench~\cite{yang2025autoverus}, VeriContest~\cite{xie2026vericontest}, and VeruSAGE~\cite{yang2025verusage}) 
and synthesis workflows or training pipelines (AutoVerus~\cite{yang2025autoverus}, AlphaVerus~\cite{aggarwal2024alphaverus}, ExVerus~\cite{yang2026exverus}, SAFE~\cite{chen2025automated}, and others~\cite{di2026reducing, wilf2025propose}) evaluate or improve LLM proof generation against fixed, human-curated specifications and bug-free code.
As frontier models increasingly solve function-level proof tasks via verifier feedback~\cite{yang2025verusage}, the bottleneck shifts from discharging proofs to defining strong, accurate system-level verification problems---the focus of \tool{}.

\para{Specification generation and evaluation.}
Recent studies generate function specifications from natural language or tests~\cite{ma2025specgen, agarwal2026verus, liu2026beyond, yang2026powerful, liu2026can}, evaluating them against official and mutated test suites~\cite{lahiri2024evaluating, endres2024can} or strengthening human-written contracts via specification testing (IronSpec~\cite{goldweber2024ironspec}).
Rather than demanding complete specifications for every internal function, \tool{} targets end-to-end system guarantees: internal contracts need only suffice for entry-level proofs, while entry specifications, external TCB contracts~\cite{peng2025asterinas}, and code patches \emph{co-evolve} through agent-synthesized Verus strength tests, live execution checks, and independent review, which incorporate some specification correctness and completeness metrics previously discussed.

\para{Prover soundness and stability.}
Prior work exposes soundness bugs in SMT solvers and verifiers via fuzzing~\cite{winterer2020unusual, park2021generative, irfan2022testing, donaldson2024randomised, leansoundnessbugs}, and studies or mitigates SMT proof instability through seed perturbation (Mariposa~\cite{zhou2023mariposa}) and context pruning (SHAKE~\cite{zhou2024context}).
\tool{} re-verifies each proof under several solver seeds and a reduced \code{rlimit} before accepting it, and pairs post-call \code{assert(false)} vacuity probes with native execution of the same code to catch contradictory TCB contracts and Verus soundness defects (\secref{sec:eval}).

\para{System verification.}
Prior work has achieved strong guarantees through person-years of expert effort (seL4~\cite{klein2009sel4}, CertiKOS~\cite{gu2016certikos}, IronFleet~\cite{hawblitzel2015ironfleet}, VeriSMo~\cite{zhou2024verismo}, Anvil~\cite{sun2024anvil}, Verified Storage~\cite{leblanc2025power}, Lion~\cite{zhou2026lion}, etc.).
Recent LLM-assisted efforts still rely on heavy human guidance (e.g., verifying xv6 with close expert supervision~\cite{kaashoek2026extending}), trust fixed expert specifications during synthesis (IDS~\cite{agarwalinductive}), or forgo full mechanical proof (FM-Agent~\cite{ding2026fm}).
\tool{} instead operates without human steering and treats neither AI outputs nor human-written specifications as ground truth. 
This uncovers specification, TCB, and code flaws even in Anvil and Verified Storage.

\section{Conclusion}
\label{sec:conclusion}

Passing proofs is often binary, whereas the quality of what a proof guarantees lies on a spectrum and must evolve.
With systematic mechanical checks grounded in checkable evidence rather than human or AI judgment, \tool{} iteratively evolves real-world Rust systems toward stronger correctness guarantees without human supervision---exposing implementation bugs, specification holes, false TCB contracts, and verifier soundness defects that even expert-verified systems missed.
As AI models advance, specific checking techniques will continue to evolve, but driving verification quality upward through checkable evidence provides a durable foundation, shifting human effort from writing code and proofs to deciding what deserves to be verified and trusted.

\bibliographystyle{plain}

\end{document}